\documentclass[11pt,a4paper]{article}
\usepackage[T1]{fontenc}
\usepackage[utf8]{inputenc}
\usepackage{lmodern}
\usepackage[margin=0.8in]{geometry}
\usepackage{microtype,amsmath,amssymb,amsthm,graphicx,booktabs,multirow,array,longtable}
\usepackage{algorithm,algpseudocode}
\usepackage[round,authoryear]{natbib}
\usepackage{xcolor}
\definecolor{sage}{HTML}{526B5C}
\usepackage[colorlinks=true,linkcolor=sage,citecolor=sage,urlcolor=sage]{hyperref}
\usepackage{caption,placeins}
\newtheorem{proposition}{Proposition}

\title{From Games to Frictional Markets:\\
How Experience Organization Governs the Transfer\\
of Self-Discovered RL Rules}
\author{Haomin Luo$^{1,2}$\\
$^{1}$University of Cambridge\\
$^{2}$Models\textsuperscript{2} AI\\
\texttt{hl682@cam.ac.uk}}
\date{September 2026}
\begin{document}
\maketitle
\begin{abstract}
Learning from experience in the real world requires reinforcement-learning
rules that remain effective when environments change and actions incur
economic costs. Disco103, a state-of-the-art self-discovered RL rule from games,
provides a strong starting point for this transfer problem. Motivated by the
era of experience and the big world hypothesis, we investigate how the
organization of target-domain experience shapes adaptation under finite
learning capacity. We separate experience organization from source-rule
initialization using structured volatility-by-momentum tasks, a
random-initialized control, and a pooled-experience control across 56 matched
seed triplets and 168 meta-training runs. At the ten-bar decision interval,
structured experience increases test Sharpe by 0.232 and compound annual
growth by 1.58 percentage points over pooling, while reducing annual turnover
by 68\%, from 16.78 to 5.32 turns; all three effects have Holm-adjusted
$p_H<0.001$. Complete trajectories from 96 additional policy evaluations
identify the associated execution behavior: direct long--short reversals
fall from 34.29\% to 11.63\%, and mean completed holding spells extend from
2.85 to 11.78 decision periods. At 20 bp one-way cost, mean Sharpe is 0.270
under structured experience and $-0.227$ under pooling. The mean
fixed-action arithmetic break-even cost rises from 13.12 to 160.78 bp,
expanding the friction breakeven margin by more than twelve-fold.
Across 1,680 checkpoint files and 403,200 meta-training steps, structured
adaptation produces parameter-change spectra with 12.7\% higher normalized
effective rank and 26.2\% lower late-stage learner-gradient magnitude spread
than pooling. The game-derived prior accelerates training, separating its
optimization value from the effect of experience organization on execution.
A finite-unroll sensitivity bound formalizes the derivative horizon, while
matched-seed subsampling establishes an exact five-seed resolution barrier
for two-sided sign-flip testing at the 5\% level and an empirical
20--30-seed planning range for the main financial contrasts.
These results establish experience organization as a first-class design
choice in financial rule adaptation. Using Disco103 as a representative
case, we formulate a general design principle for transferring
self-discovered RL rules and learned optimizers to frictional real-world
systems: organize target-domain experience as deliberately as the update
rule itself.
\end{abstract}

\vspace{0.5em}
\section{Introduction}
\label{sec:introduction}

Learning from sustained interaction is central to the proposed era of
experience~\citep{silver2025experience}. The challenge grows when an agent
must act in a changing environment whose complexity exceeds its capacity.
The big world hypothesis makes this constraint explicit: useful intelligence
depends on continually forming workable approximations within finite
representational and computational resources~\citep{javed2024bigworld}.
This perspective gives the organization of experience a scientific role.
Which situations a learner revisits, how different conditions are grouped,
and how credit is assigned across them determine what its limited capacity
can learn from a heterogeneous stream.

Self-discovered reinforcement learning makes this question especially timely.
DiscoRL demonstrated that experience can produce a state-of-the-art (SOTA)
learning rule, surpassing hand-designed rules on established game benchmarks
and transferring to environments outside discovery~\citep{oh2025discovering}.
Its released Disco103 rule was discovered across 103 environments from
Atari, ProcGen, and DMLab-30. We choose Disco103 precisely because this
benchmark strength and transfer record provide a compelling starting point:
what does it take to adapt a powerful game-based self-discovered rule to an economic
environment with changing regimes and costly actions?

Financial markets put a specific pressure on transfer. An action changes a
position, and changing that position consumes return through transaction
costs. A direct reversal incurs two one-way trades. The target stream also
mixes market conditions with different volatility and momentum, so responding
quickly and responding usefully become different optimization demands.
This is a test of how a strong learning rule uses financial experience.
The economic value of adaptation must be assessed jointly through return,
position persistence, and the cost of acting~\citep{hambly2023finance,millea2021critical}.

Our hypothesis is that persistent regime exposure supplies an inductive bias
for this adaptation. Pooling all eligible dates gives every learner access
to the same heterogeneous history. Assigning learners to recurring economic
states instead creates distinct, sustained streams within that history.
Volatility and momentum provide simple observable coordinates for this
allocation. In a finite-capacity system, such allocation changes which
training signals meet within a learner and which meet only through the
shared rule update. It also gives a concrete experimental form to selective
credit assignment in noisy experience streams~\citep{oaklab2026experience}.
The resulting question is whether this organization improves the financial
behavior produced by adapting Disco103.

We study a panel of 36 U.S. large-cap equities spanning 2010--2026 with a
shared bilevel learning system. Three arms identify two conditional effects.
C combines Disco103 initialization with four volatility-by-momentum task
populations; E uses random initialization with the same tasks; U uses
Disco103 with pooled dates. C$-$U measures the effect of experience
organization at the SOTA starting point, while C$-$E measures the value of
that starting point under structured financial experience. The arms share
the financial history, learning architecture, meta-step budget, and
evaluation procedure. Fifty-six matched triplets concentrate replication
on these two comparisons, yielding 168 complete meta-training runs.

The main finding is a separation between optimization and execution.
Disco103 initialization produces earlier reward gains and greater training
improvement than random initialization. Experience organization, at the same
Disco103 initialization, improves ten-bar test return while sharply reducing
trading. Structured experience raises Sharpe by 0.232 and compound annual
growth by 1.58 percentage points, and cuts annual turnover from 16.78 to
5.32 turns. Both ingredients therefore matter, with their most clearly
resolved benefits appearing at different stages of the transfer process.

Four contributions develop this result from economic outcomes to the
learning process that produces them.
\begin{enumerate}
\item \textbf{Financial transfer with lower friction sensitivity.}
The matched C$-$U comparison establishes a better ten-bar return--turnover
profile. A complementary evaluation of 96 policies from 16 frozen-rule
triplets traces this advantage across 0--20 bp one-way costs. At 20 bp,
the Sharpe difference reaches 0.498, with a 95\% paired interval of
$[0.271,0.687]$. Mean policy-level arithmetic break-even cost is
160.78 bp for C and 13.12 bp for U.
\item \textbf{Trading persistence as the execution signature.}
Complete action trajectories show a reduction in direct long--short
reversals from 34.29\% to 11.63\% and an increase in mean completed
holding spells from 2.85 to 11.78 decisions. Lower turnover recurs at
the five-bar interval and across the observed market-state slices.
\item \textbf{A geometric and dynamical account of rule adaptation.}
Analysis of 1,680 checkpoints and 403,200 logged meta-steps shows that
structured experience yields broader parameter-change spectra and more
balanced learner-gradient magnitudes. The normalized effective rank of
$\Delta W$ is 12.7\% higher than under pooling. Thus more persistent
trading accompanies greater, more broadly distributed rule adaptation.
\item \textbf{Theory and replication at the scale of the comparison.}
A finite-unroll sensitivity bound describes the derivative omitted by
truncated backpropagation. Matched-seed subsampling connects an exact
few-seed testing barrier to empirical precision and Holm rejection
frequencies, providing a 20--30-seed planning reference for these effects.
\end{enumerate}

\begin{figure}[!htbp]
\centering\includegraphics[width=\textwidth]{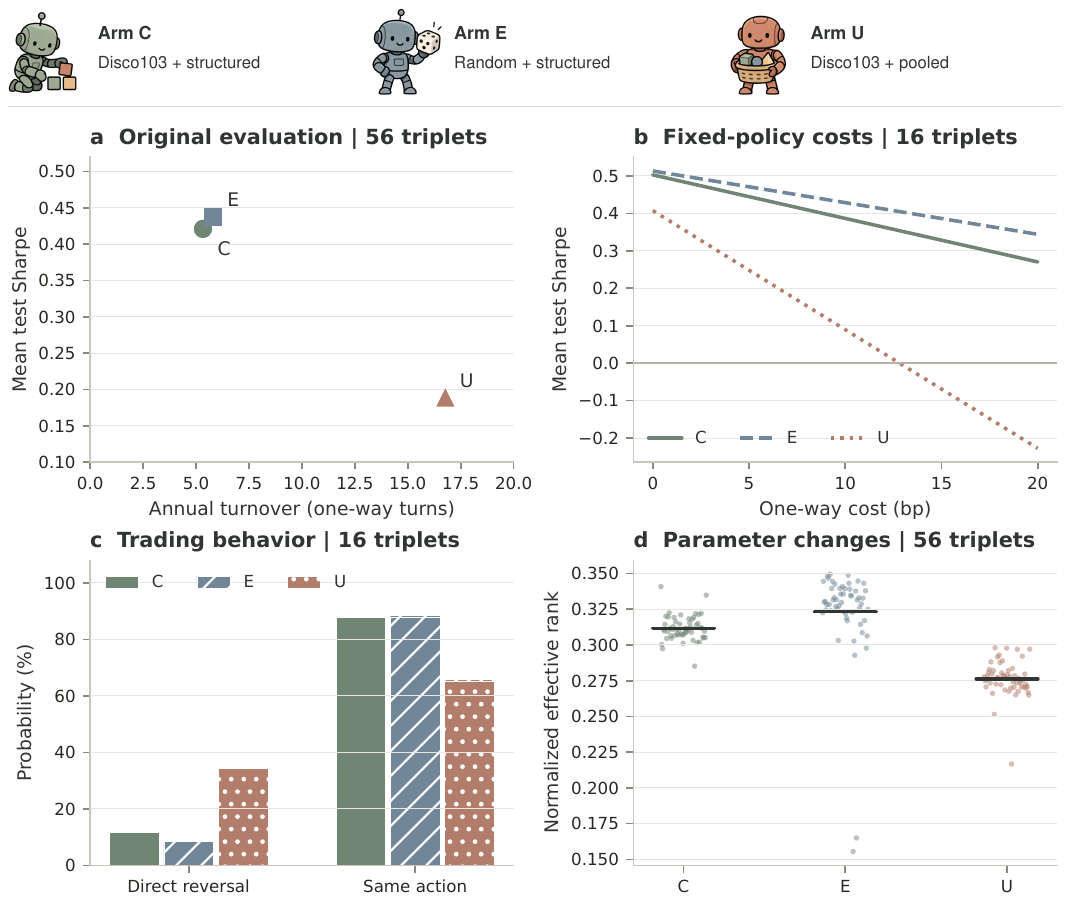}
\caption{Experience organization across optimization and execution.
\textbf{a:} original ten-bar return and turnover levels, averaging four
evaluation seeds within each of 56 meta-seeds.
\textbf{b:} complementary fixed-policy Sharpe curves at 0--20 bp, averaging two
evaluation seeds within each of 16 selected meta-seeds.
\textbf{c:} direct-reversal and same-action probabilities in that complementary
evaluation. \textbf{d:} normalized effective rank of parameter changes,
averaged over five major rule matrices for all 56 original meta-seeds.
C is structured/Disco103, E structured/random, and U pooled/Disco103.
Panels a--c show arm means; panel d shows individual seeds with black mean
marks. Uncertainty and complete contrasts appear in the dedicated figures
and tables.}
\label{fig:overview}
\end{figure}

Figure~\ref{fig:overview} brings the main evidence together. The original
56-triplet experiment identifies training-procedure effects; the
complementary 16-triplet evaluation resolves complete trading behavior.
Decision-interval and regime-support tests then ask how those effects
change with the target task. This design connects the broader question of
learning from organized experience to measurable financial execution.

\section{Related Work}
\label{sec:related_work}

\paragraph{Self-discovered update rules and learned optimizers.}
Learned optimizers map optimization state to parameter
updates~\citep{andrychowicz2016l2l}; automated RL extends this search to algorithm
components and complete update rules~\citep{parkerholder2022autorl}. DiscoRL
discovers rules across game populations and evaluates their transfer to held-out
game families~\citep{oh2025discovering}. The meta-level search design determines
which experience informs the resulting rule~\citep{goldie2025meta}.
Optim4RL and OPEN show the value of RL-specific inductive biases in learned
optimization~\citep{lan2024optim4rl,goldie2024open}, while temporal objective
discovery explicitly conditions on the training horizon to improve transfer
across horizons~\citep{jackson2024temporal}. Classical meta-RL methods, including
MAML, RL$^2$, and recurrent learning-to-learn, likewise acquire inductive bias
from their meta-training tasks~\citep{finn2017maml,duan2016rl2,wang2016l2rl}.
Disco103's state-of-the-art benchmark performance motivates its use as our
source rule. The financial comparison tests how its initialization and
target experience allocation contribute to adaptation.

\paragraph{Experience distributions and structured tasks.}
Coreset selection changes sample efficiency~\citep{zhan2025coreset}, curricula
change transfer~\citep{zhang2024curriculum}, and explicit cross-task structure
can improve generalization~\citep{he2026cross}. Procedural generation expands
task coverage in games~\citep{cobbe2020procgen}. Alchemy evaluates whether agents
exploit the structure of a task distribution~\citep{wang2021alchemy}, and Kumar
et al. compare a structured distribution with a complexity-matched null to
separate generative structure from statistical difficulty~\citep{kumar2021structured}.
Meta-World evaluates transfer across tasks~\citep{yu2019metaworld}; broader
transfer studies treat negative transfer as a measurable outcome when source and
target differ~\citep{zhu2023transfer,deleu2018negative}. Our structured-versus-pooled
comparison measures the effect of assigning each financial learner a persistent
regime population.

\paragraph{Non-stationary and continual learning.}
Continual RL studies evolving task and transition
distributions~\citep{pan2025continual,lomonaco2020continual}. Lifelong learning
frames adaptation through the stability--plasticity
trade-off~\citep{parisi2019lifelong}, and non-stationary methods distinguish abrupt
changes from gradual drift~\citep{padakandla2020nonstationary,gama2014drift}.
Financial continual-learning systems transfer knowledge across market
periods~\citep{katsikas2024continual}. The big world hypothesis frames the computational constraint: an agent
must continually use approximate knowledge in an environment larger than its
capacity~\citep{javed2024bigworld}. Oak Lab's experience-learning article
illustrates selective credit assignment with noisy-stream and NetworkIDBD
examples~\citep{oaklab2026experience}. Our contribution evaluates a specified
regime-conditioned experience allocation during historical adaptation, then
measures the behavior retained by the resulting fixed policy.

\paragraph{Financial RL and evaluation.}
Financial RL covers trading, execution, and portfolio optimization, with costs
and changing market conditions central to
evaluation~\citep{hambly2023finance,millea2021critical,liu2022finrl}.
Regime-switching models describe dynamics that vary across latent
states~\citep{hamilton1989regime}; meta-learning has been applied to volatility
adaptation and rapidly changing markets~\citep{tuzsus2024volatility,tian2024fastchanging},
including neuro-symbolic trading systems~\citep{harini2023neurosymbolic}.
The deflated Sharpe ratio accounts for selection and
non-normality~\citep{bailey2014deflated}, the probability of backtest overfitting
addresses model selection~\citep{bailey2016probability}, and the number of
predictors tested affects significance thresholds~\citep{harvey2016crosssection}.
Temporal separation and cost-aware validation are therefore integral to the
experimental protocol~\citep{lopezdeprado2018aml}. Our paired design measures
training-procedure variation on a common market path; the sampling uncertainty
of that path remains a separate quantity~\citep{lo2002sharpe}.

\paragraph{Optimization diagnostics and replication.}
Self-discovered-rule transfer can be examined at the parameter, derivative, and
policy levels. Matrix spectra describe how parameter changes are distributed;
finite-unroll derivatives describe sensitivity to the retained optimization
history; action trajectories describe the policy's realized decisions. We
measure these objects separately within the same C/E/U design. The use of
matched-seed distributions and interval estimates follows the evaluation
principles emphasized by \citet{agarwal2021precipice}. Our subset analysis
adds a test-specific resolution calculation and a direct empirical account
of how the financial contrasts change with replication.

\section{Method: Separating Initialization from Experience Organization}
\label{sec:method}

\subsection{A shared bilevel learning system}
\begin{figure}[!htb]
\centering
\includegraphics[width=\textwidth]{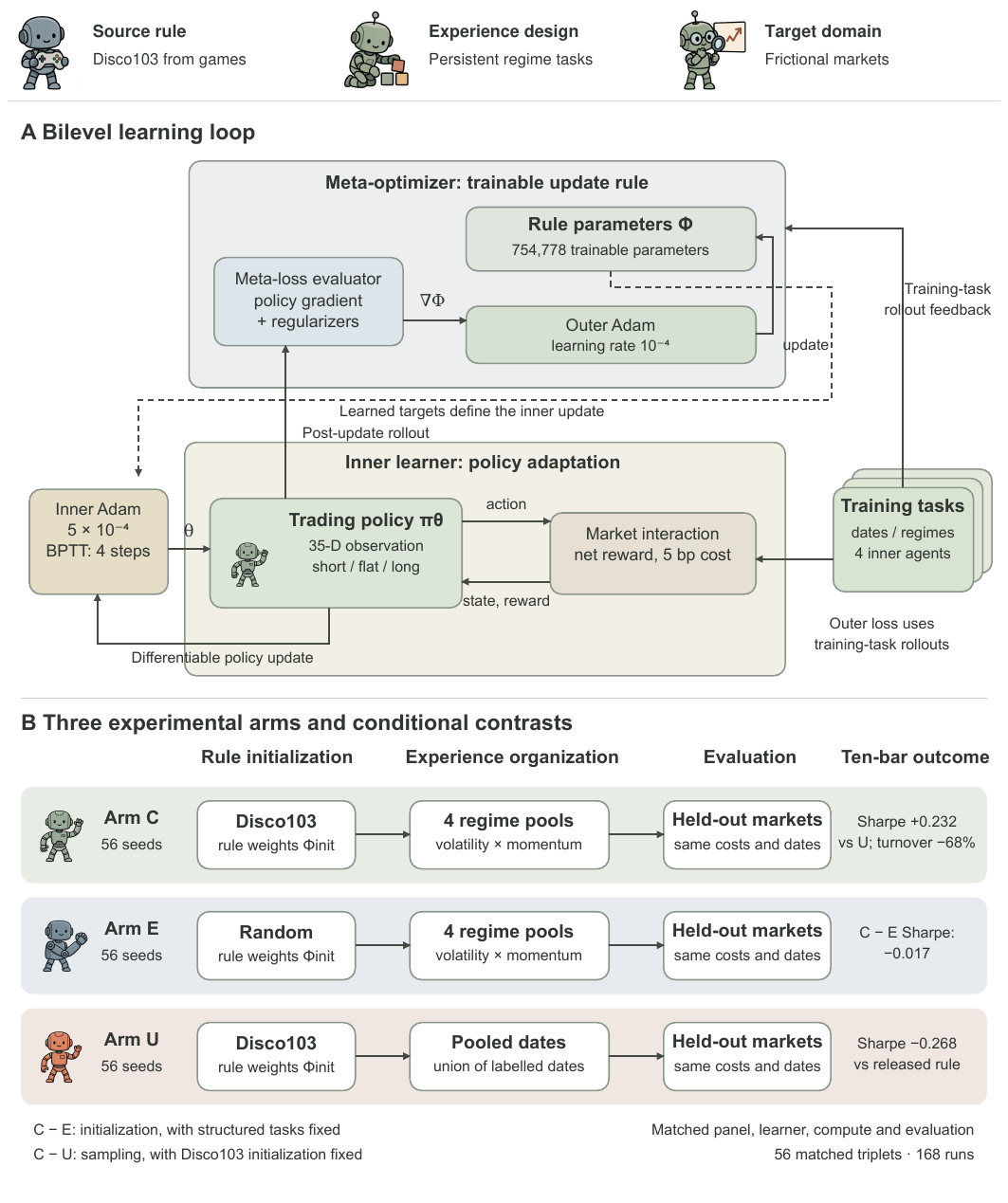}
\caption{Architecture and experimental design. \textbf{A:} the outer optimizer
learns the update rule through differentiable policy adaptation on training-task
rollouts. The inner policy interacts with the financial environment through
observations, actions, and net rewards. \textbf{B:} C, E, and U share the same
learning system and evaluation protocol; rule initialization and experience
organization define the two conditional contrasts. The outcome annotations refer
to the ten-bar experiments.}
\label{fig:architecture}
\end{figure}

Figure~\ref{fig:architecture} shows the common learning system and the three
experimental arms. An inner learner adapts a trading policy through an update
rule with parameters $\Phi$. An outer optimizer updates that rule through the
inner learning trajectory. This separation lets us change the source of the rule
initialization independently of the financial task population.

The inner learner uses a feed-forward ReLU torso without layer normalization,
followed by an action-conditional LSTM head. Each output passes through one ReLU
hidden layer. Inner updates use differentiable Adam with learning rate
$5\times10^{-4}$, betas $(0.9,0.999)$, and $\epsilon=10^{-8}$; per-element
parameter updates are clipped to $\pm1$. The four learner meta-gradients are averaged before one shared outer Adam
optimizer updates all 754{,}778 rule parameters with learning rate $10^{-4}$. The computational graph
retains four inner steps for backpropagation through time.

The outer objective uses a post-update rollout from the agent's training task.
It combines a policy-gradient loss based on normalized advantages with the
configured regularization terms. Gradients flow through the inner updates to the
rule parameters. The outer gradient is computed entirely from training-task rollouts;
calendar validation and test periods supply the financial evaluation.

\subsection{Arms and conditional contrasts}
Let $a\in\{C,E,U\}$ denote an arm and $s\in\{0,\ldots,55\}$ a meta-seed.
All arms receive the same panel, inner learner, meta-step budget, evaluation
procedure, and cost model. C initializes the rule from released Disco103 weights
and uses four structured task pools. E uses the same pools with random rule
initialization. U starts from Disco103 and pools the labelled training dates.
All rule tensors remain trainable in every arm. For an outcome $Y$,
\begin{equation}
D_s^{CE}=Y_{C,s}-Y_{E,s},\qquad D_s^{CU}=Y_{C,s}-Y_{U,s}.
\label{eq:contrasts}
\end{equation}
The shared reference C makes the two comparisons directly interpretable:
$D^{CE}$ measures initialization conditional on structured tasks, and $D^{CU}$
measures sampling conditional on Disco103.

The design concentrates replication on these two scientific questions.
Fifty-six matched triplets provide a common basis for estimating their
effect distributions across optimization paths. The shared reference arm
keeps each comparison tied to a single stated intervention.

\subsection{Financial task populations}
\begin{figure}[!htb]
\centering
\includegraphics[width=\textwidth]{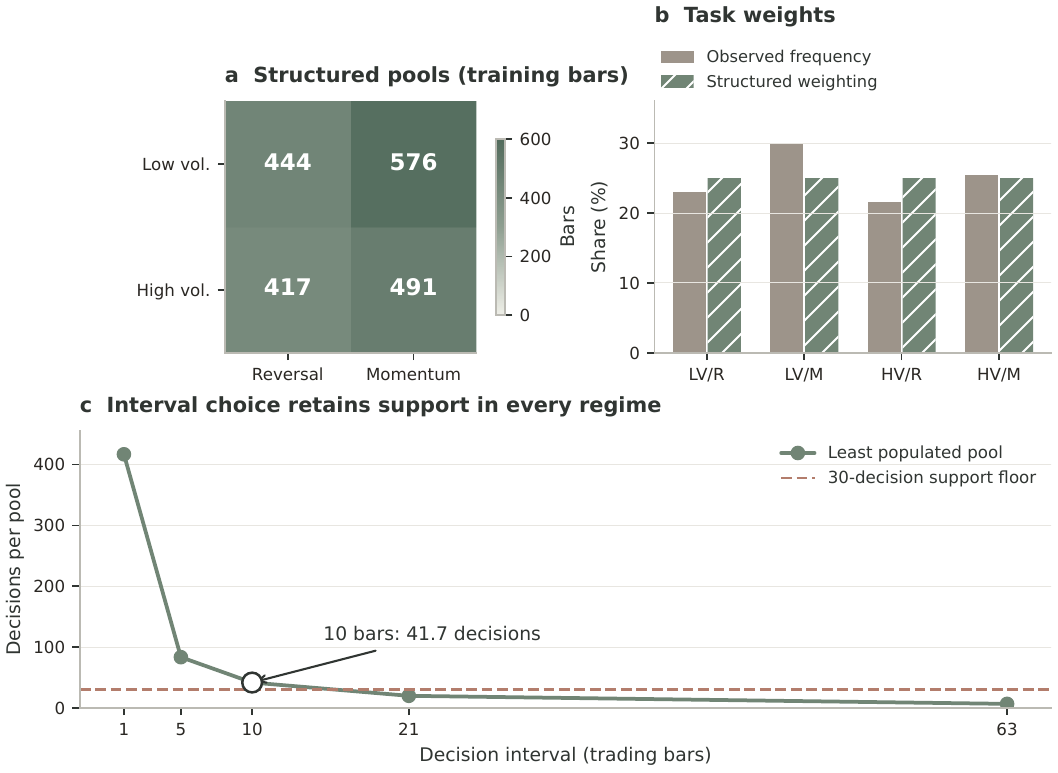}
\caption{Task population and decision support. \textbf{a:} labelled training bars
in the four volatility-by-momentum pools. \textbf{b:} observed regime frequency
and the equal task weights used by C and E; LV/HV denote low/high volatility,
and R/M reversal/momentum. \textbf{c:} support in the smallest pool across the
recorded candidate intervals, calculated as $417/H$. The ten-bar interval is the
longest candidate clearing the recorded 30-decision floor in every pool. Lines
connect the evaluated interval choices.}
\label{fig:tasks}
\end{figure}

Volatility is the 21-day rolling standard deviation of the equal-weight market
return, divided at its training-period median. Momentum is the sign of a 63-day
trailing mean return of a 12-minus-1 cross-sectional momentum
book~\citep{jegadeesh1993returns}. Crossing these two labels yields low- and
high-volatility states, each with reversal and momentum states. Their training
pools contain 444, 576, 417, and 491 bars (Figure~\ref{fig:tasks}).

C and E permanently assign one of four inner agents to each pool. Each task
therefore receives one-quarter of the population weight, making the contribution
of a regime independent of its observed frequency. U assigns all four agents to
the union of the labelled dates, or 1{,}928 bars, with independently seeded
streams. Its per-agent date support is $3.35\times$--$4.62\times$ that of the
structured agents. Task identifiers select pools; the policy input remains the
same 35-dimensional observation in all arms.

At each stream reset, the sampler draws four length-three blocks from consecutive
positions in the relevant filtered pool. It concatenates those blocks, retaining
repeated draws, and sorts the resulting twelve-decision itinerary in calendar
order (Algorithm~\ref{alg:sampler}). The blocks are adjacent in filtered-pool
order, so dates separated in the full calendar can appear next to one another
within a regime block. Both C and U sort their sampled itineraries; the
intervention changes the pool and population weighting. Original holding-period
payoffs are attached to the sampled dates, creating repeated regime exposure
within a deliberately constructed training stream.
For learner $j$, the eligible support is $\mathcal P_C^{(j)}=\mathcal P_j$
under structured experience and $\mathcal P_U^{(j)}=\bigcup_{k=1}^4\mathcal P_k$
under pooling. The environment class, payoff tensor, cost model, reward scale,
episode length, and per-agent seed formula are shared.

\begin{algorithm}[!htbp]
\caption{Block itinerary for one training stream}
\label{alg:sampler}
\begin{algorithmic}[1]
\Require filtered date pool $\mathcal{P}$ of size $m$, block length $b=3$, itinerary length $L=12$
\State $n\leftarrow\lceil L/b\rceil$
\State Draw starts $s_1,\ldots,s_n\sim\mathrm{Unif}\{0,\ldots,m-b\}$ independently
\State Initialize an empty list $\mathcal{I}$
\For{$k=1,\ldots,n$}
\For{$j=0,\ldots,b-1$}
\State Append $\mathcal{P}[s_k+j]$ to $\mathcal{I}$
\EndFor
\EndFor
\State \Return the first $L$ entries of $\mathcal{I}$ sorted in calendar order
\end{algorithmic}
\end{algorithm}

\subsection{Training progress and held-out outcomes}
Let $r_{a,s,t}$ be the mean inner training reward at meta-step
$t\in\{1,\ldots,2400\}$. We measure training progress by
\begin{equation}
\Delta_{a,s}=\frac1{600}\sum_{t=1801}^{2400}r_{a,s,t}
-\frac1{600}\sum_{t=1}^{600}r_{a,s,t}.
\label{eq:trajectory}
\end{equation}
The two windows summarize late and early performance in basis points of net
sleeve return. The full trajectories show when improvement develops; the scalar
summary supports a paired comparison across meta-seeds.

For held-out evaluation, each final adapted rule is scored under four evaluation
seeds. We average those rows within the meta-seed before comparing arms.
Test Sharpe and CAGR measure return; turnover measures position changes; maximum
drawdown measures downside excursions. Entropy ratio is policy entropy divided
by the maximum entropy of the three-action policy. Maximum action fraction is
the largest share assigned to a single action. These last two quantities
describe policy concentration, with a constant-action policy as an informative
extreme. All six endpoints enter the reported held-out analysis.

\subsection{Paired inference}
The meta-seed is the independent replication unit. For a contrast vector $d$,
the two-sided sign-flip test compares $|\bar d|$ with
$|n^{-1}\sum_i\epsilon_i d_i|$, where $\epsilon_i\in\{-1,+1\}$ are independent
signs. The null reference distribution is invariant to independent sign
changes of the paired differences, as with independent differences symmetric
about zero. Exact testing denotes complete enumeration under this null.
We enumerate signs for $n\leq20$ and sample 100{,}000 sign assignments
otherwise. Intervals use 20{,}000 paired bootstrap resamples with fixed seed
20260806. The ten-bar held-out family contains six metrics and two contrasts,
or twelve tests, with one Holm correction across the family. The five-bar
held-out analysis uses its own twelve-test family. Training-trajectory and
regime-withholding analyses retain their own estimands and inference.

Pairing estimates algorithmic variation on the common market path.
Cross-seed intervals quantify this source of uncertainty; the deterministic
controls use market-path intervals to describe temporal sampling uncertainty.

\subsection{Finite-window meta-gradients and experience sensitivity}
\label{sec:theory}

The differentiated inner state includes policy parameters, Adam moments,
target parameters, and recurrent rule state. Conditional on a sampled batch
$\xi_k$, write its implemented update as
\begin{equation}
z_{k+1}=F_\Phi(z_k,\xi_k),\quad
D_{k+1}=A_kD_k+B_k,
\label{eq:state-recursion}
\end{equation}
where $D_k=\partial z_k/\partial\Phi$, $A_k=\partial F_\Phi/\partial z_k$,
and $B_k=\partial F_\Phi/\partial\Phi$.
Discrete sampling and the implementation's stop-gradient conventions are held
fixed. The comparison below extends the derivative window on the same local
state path at fixed $\Phi$.

\begin{proposition}[Sensitivity omitted at a truncation boundary]
\label{prop:truncation}
Consider a terminal loss $L(z_K,\Phi)$ and a truncation retaining the last
$h$ inner updates, with $\widetilde D_{K-h}=0$. On the same differentiable
state path and using compatible norms, if $\|\nabla_zL\|\leq G$, then
\begin{equation}
\|g_K-\widetilde g_K\|
\leq G\left(\prod_{j=K-h}^{K-1}\|A_j\|\right)\|D_{K-h}\|.
\label{eq:truncation-bound}
\end{equation}
If $\|A_j\|\leq\rho$ and the relevant boundary derivatives satisfy
$\sup_j\|D_j\|\leq M$, with common constants across the compared windows,
the bound is $GM\rho^h$.
\end{proposition}

Subtracting the derivative recursions cancels the shared $B_k$ terms and
leaves $D_K-\widetilde D_K=A_{K-1}\cdots A_{K-h}D_{K-h}$.
Applying the terminal-loss derivative gives the bound. Appendix~\ref{app:proof}
provides the full derivation, intermediate-loss extension, and a batch
perturbation bound.

Proposition~\ref{prop:truncation} supplies an analytical tool for choosing
the derivative horizon: under the uniform contraction condition $\rho<1$,
the omitted sensitivity has an exponentially decreasing envelope in $h$.
Our implementation uses $h=4$, retaining derivatives through learned
targets and adaptive optimizer state within each window. Detaching at the
boundary fixes the graph length. The bound identifies the state Jacobians
and boundary sensitivity as the quantities governing truncation fidelity.

\section{Financial Substrate and Experimental Protocol}
\label{sec:experiment}

\subsection{Panel, observations, and temporal evaluation}
We study a sector-diverse panel of 36 U.S. large-cap equities using daily adjusted
OHLCV data from 2010-01-04 to 2026-07-30, downloaded through Yahoo Finance.
Training decision dates end on 2018-12-31 and validation ends on 2021-12-31.
The ten-bar test opens at the 2021-12-31 boundary and its complete holding
periods end during 2022--2026. Splits are defined on decision starts; a small
set of late-2018 training payoffs reaches early January 2019, within
validation and before testing. Appendix~\ref{app:boundary} specifies the
complete payoff endpoints and training schedules.
The complete equity list and feature-handling conventions appear in
Appendix~\ref{app:implementation}.

Each asset observation contains 14 price and volume features, four shared SPY/VIX
context features, 14 same-date cross-sectional ranks, and a three-element
current-position one-hot vector. The resulting 35 dimensions expose both the
market state and the position from which trading costs are incurred. Ranks use
the available cross-section on the date. Missing tradable bars remain missing;
SPY/VIX context is forward-filled. Split- and dividend-adjusted prices provide
continuity across the sample. The panel is a fixed contemporary universe with
retrospective vendor adjustments; its implications for external validation are
discussed in Section~\ref{sec:discussion}.

\subsection{Actions, net rewards, and costs}
The policy independently selects short, flat, or long positions
$p_{i,t}\in\{-1,0,+1\}$ for each asset. Portfolio return is the equal-weight
mean of 36 fixed-notional sleeves with unit position bounds and no volatility
scaling. Cross-sectional excess return subtracts the mean return over valid
assets $\mathcal V_t$:
\begin{equation}
r^{x}_{i,t}=r_{i,t}-N_t^{-1}\sum_{j\in\mathcal V_t}r_{j,t}.
\end{equation}
At the main ten-bar interval, $H_{i,t}=\sum_{j=0}^{9}r^x_{i,t+j}$ and
\begin{equation}
R^{net}_{i,t}=p_{i,t}H_{i,t}-5\!\times\!10^{-4}|p_{i,t}-p_{i,t^-}|.
\label{eq:payoff}
\end{equation}
A one-way unit position change therefore costs 5 basis points, and a direct
short-to-long change costs twice as much. The training reward is $10^4R^{net}$,
so one reward unit is one basis point of a sleeve's net holding-period return.
This explicit cost penalizes repeated repositioning throughout training and
evaluation.

Annualization uses $P=25$ at ten bars and $P=50$ at five bars. Turnover is $P$
times the mean cross-sectional absolute position change, expressed as annual
one-way notional turns. Sharpe is $\bar R\sqrt P/s_R$. CAGR compounds the period
returns; the original maximum drawdown is the minimum equity-to-running-peak ratio
minus one, with the running peak starting at the first post-trade equity.
The complementary risk analysis also reports an initial-equity-anchored
definition that includes capital 1 before the first trade
(Appendix~\ref{app:accounting}).
Cross-sectional centering gives a constant-long book approximately zero return,
providing a direct check on the payoff and compounding conventions.

\subsection{Choosing a supported decision interval}
The decision horizon must retain both predictive content and enough observations
within each task. A linear probe on the agent's features diagnoses the first
requirement. Its validation-only selection rule maximizes the overlap-corrected
information ratio among horizons retaining at least thirty independent windows.
This selects twenty-one bars, with a corrected ratio of 2.07 compared with the
naive 4.82. The task-population requirement then determines the main RL interval:
ten bars is the longest recorded candidate for which all four pools exceed the
30-decision support floor. The smallest pool contains 41.7 decisions at ten
bars, compared with 19.9 at twenty-one (Table~\ref{tab:substrate}).

\begin{table}[!htbp]
\centering\small
\caption{Decision-interval diagnostics. Validation columns describe the
supervised linear probe on non-overlapping windows. ``Supported'' indicates
whether every task pool clears the recorded 30-decision floor. The bold row is
the main RL interval. Test probe values provide context for the separately
reported five-bar sensitivity analysis.}
\label{tab:substrate}
\begin{tabular}{rrrrrcr}\toprule
& \multicolumn{2}{c}{Validation} & \multicolumn{4}{c}{Test / task support}\\
\cmidrule(lr){2-3}\cmidrule(lr){4-7}
Interval & Windows & ICIR & Decisions & Smallest pool & Supported & Probe Sharpe\\\midrule
1 & 757 & $-0.11$ & 1147 & 417.0 & yes & $+0.08$\\
5 & 151 & $0.63$ & 229 & 83.4 & yes & $+0.80$\\
\textbf{10} & 75 & $0.72$ & \textbf{114} & \textbf{41.7} & \textbf{yes} & $+0.45$\\
21 & 36 & $\mathbf{2.07}$ & 54 & 19.9 & no & $+0.26$\\
63 & 12 & $1.87$ & 18 & 6.6 & no & $+0.35$\\\bottomrule
\end{tabular}
\end{table}

The ten-bar test window contains 114 non-overlapping decision periods. The
paired design uses the common window to resolve differences between training
procedures, while absolute levels describe their realized behavior on this path.

\subsection{Experimental families and computation}
The main family comprises 56 C/E/U triplets, or 168 runs. Each run uses four
agents, 2{,}400 meta-steps, a BPTT window of four, inner batch size 32, inner
rollout length 16, and hidden width 256. The agent discount is 0.997 and inner
batches are fully on-policy. Outer Adam uses neither a learning-rate schedule
nor global-norm clipping. Final-rule evaluation runs for 3{,}000 inner steps
under seeds 0--3, with deterministic test actions.

A second family repeats C/E/U at five bars for 16 matched triplets, totaling
48 runs. A third family withholds momentum or volatility regimes and compares
C with E under six matched meta-seeds per split, totaling 24 runs.
Conventional PPO, A2C, and DQN receive the same training MDP and
2{,}784{,}000 environment transitions per seed. Each has four training seeds.
Deterministic reversal, low-volatility, constant-long, and released-Disco103
references use the same test window and cost accounting.

Every run is evaluated from its final rule checkpoint. The trajectory
summary and five-bar sensitivity analysis were chosen during pilot work,
including inspection of the five-bar test probe. We retain those choices
and analyze the resulting families separately. Training-regime construction
uses dates through 2018; Appendix~\ref{app:implementation} records the
protocol choices, evaluation recovery, and remaining momentum-book timing check.

\subsection{Complementary evidence at four levels}
\label{sec:evidence-design}

We evaluate the transfer process at the level of rule geometry, optimization
dynamics, trading decisions, and financial outcomes. The original 56 triplets
supply all checkpoint and training-log analyses. A complementary financial
batch selects 16 of their final-rule triplets using seed 20260927 before
observing the new results. It freezes those rules and repeats 3,000 inner
iterations under evaluation seeds 0 and 1, then tests fixed deterministic
policies. This yields 96 policies without additional outer meta-training.
The two evaluations retain separate meta-seed summaries and test families.

\begin{table}[!htbp]
\centering\small
\caption{Evidence coverage and inferential units. Repeated checkpoints,
training steps, and asset-periods are measurements within a run. Matched
meta-seeds define the replication unit for arm contrasts.}
\label{tab:evidence}
\begin{tabular}{>{\raggedright\arraybackslash}p{3.8cm}>{\raggedright\arraybackslash}p{7.5cm}r}\toprule
Evidence & Coverage and measured object & Matched seeds\\\midrule
Original endpoints & 168 rules $\times$ 4 inner-evaluation seeds & 56\\
Rule geometry & 1,680 files; 754,778 parameters per rule & 56\\
Training dynamics & 168 runs $\times$ 2,400 logged meta-steps & 56\\
Complementary policies & 16 triplets $\times$ 2 inner seeds; 96 policies & 16\\
Trading trajectories & 114 periods $\times$ 36 assets per policy & 16\\
Matched-state probes & 864 original and 684 strict-batch backward passes & 6 or 5\\\bottomrule
\end{tabular}
\end{table}

The geometry family contains six endpoints and two contrasts, and the training
diagnostic family seven endpoints and two contrasts. The complementary
financial family fixes six endpoints: 20 bp Sharpe, arithmetic break-even cost,
direct-reversal rate, same-action rate, flat share, and active-slot count.
Its twelve tests use all $2^{16}=65,536$ sign assignments and 20,000 paired
bootstrap resamples. Geometry and training diagnostics use 100,000 sampled
sign flips. These retrospective analyses of the completed experiment used module
plans fixed before calculating the new endpoints. Appendix~\ref{app:statistics} lists every family.

Additional gradient probes compare rules on common random or trained learner
states and common batches. They perform backward passes without updating
parameters. Factor regressions use time-series HAC uncertainty, while risk,
calendar slices, asset preferences, and exposure coefficients are descriptive
summaries. These levels of analysis keep optimization replication, conditional
gradient signals, and the common market history identifiable throughout.

\section{Results}
\label{sec:results}

The main comparison asks whether organizing financial experience improves the
adapted policy when initialization and compute are shared.

\subsection{Structured sampling improves the return--turnover profile}
At ten bars, structured task sampling raises held-out Sharpe by $+0.232$
(95\% CI $[0.163,0.302]$) and CAGR by $+0.0158$
($[0.0118,0.0199]$) relative to pooled dates. The latter corresponds to
1.58 percentage points of annualized growth. Annual turnover falls by
11.45 turns ($[-12.67,-10.11]$), from 16.78 in U to 5.32 in C: a 68\%
reduction. All three effects survive the joint twelve-test Holm correction at
$p_H<10^{-3}$ (Tables~\ref{tab:levels} and~\ref{tab:outcomes}).

\begin{figure}[!htbp]
\centering\includegraphics[width=\textwidth]{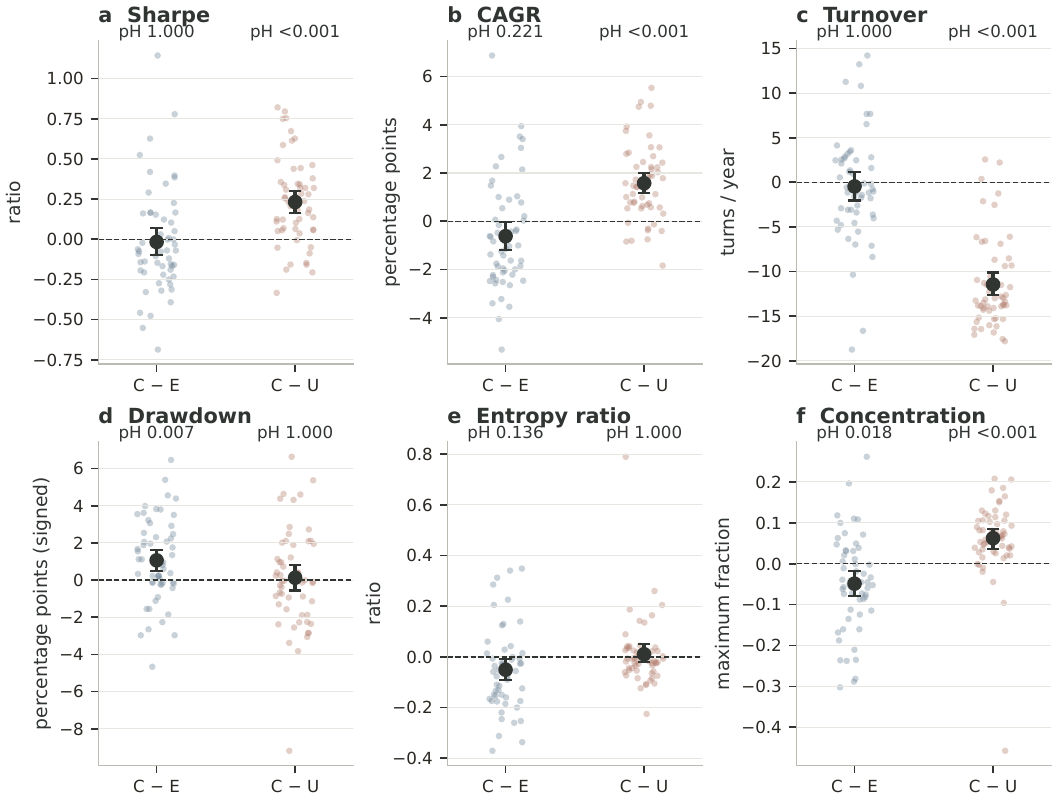}
\caption{Paired ten-bar effects across all 56 matched meta-seeds. Each colored
point is a meta-seed difference after averaging four evaluation seeds; black
points and bars show the recorded paired mean and 95\% bootstrap interval.
$p_H$ values use one Holm family of twelve tests. CAGR and signed drawdown are
in percentage points. A negative turnover contrast means fewer annual turns;
positive signed drawdown means a smaller drawdown magnitude. Action concentration
is the maximum action fraction.}
\label{fig:effects}
\end{figure}

The combination of a higher risk-adjusted return and fewer position changes is
the main benefit of the structured population. Figure~\ref{fig:effects} shows
the individual paired outcomes behind the averages. Maximum action fraction
rises by $0.062$ in C relative to U, indicating greater concentration in the
most frequent action. Entropy ratio and maximum drawdown have intervals spanning
zero after this sampler change. The observed profile therefore combines lower
trading activity with more concentrated action choices.

The initialization comparison answers a different question. C$-$E Sharpe is
$-0.017$ ($[-0.097,+0.072]$; $p_H=1$), and turnover is $-0.46$
($p_H=1$). Entropy ratio and CAGR are lower in C at the point estimate, with
$p_H=0.136$ and $0.221$. C has a smaller drawdown magnitude
($+0.011$ signed difference, $p_H=0.007$) and a lower maximum action fraction
($-0.049$, $p_H=0.018$). The source prior's resolved benefits lie in drawdown and training progress
(Section~\ref{sec:training-progress}); the experience-organization contrast
resolves the ten-bar return--turnover improvement. This separates the
optimization value of a strong starting rule from the target-domain
inductive bias supplied by structured experience.

\begin{table}[!htbp]\centering\small
\caption{Ten-bar held-out levels. Each learned-arm value averages 56 meta-seeds, after averaging four evaluation seeds within each run. CAGR and drawdown are shown as percentages; turnover is annual one-way notional turns.}
\label{tab:levels}
\begin{tabular}{lrrrr}\toprule
Metric & C & E & U & Released \\\midrule
Sharpe & 0.421 & 0.438 & 0.189 & 0.457 \\
CAGR & 2.48 & 3.10 & 0.90 & 2.29 \\
Turnover & 5.32 & 5.79 & 16.78 & 12.89 \\
Drawdown & -9.56 & -10.62 & -9.69 & -6.79 \\
Entropy ratio & 0.654 & 0.705 & 0.644 & 0.630 \\
Concentration & 0.593 & 0.642 & 0.531 & 0.514 \\
\bottomrule\end{tabular}
\par\vspace{10pt}
\caption{Paired ten-bar effects: mean [95\% bootstrap interval], with Holm-adjusted $p_H$ across the six endpoints and two contrasts (12 tests). Drawdown is signed. Concentration is the fraction of decisions assigned to the most frequent action.}
\label{tab:outcomes}
\begin{tabular}{lp{5.0cm}rp{5.0cm}r}\toprule
& \multicolumn{2}{c}{C$-$E: initialization} & \multicolumn{2}{c}{C$-$U: sampling} \\
Metric & Mean [95\% CI] & $p_H$ & Mean [95\% CI] & $p_H$ \\\midrule
Sharpe & $-0.017$ [$ -0.097, +0.072$] & $1.000$ & $+0.232$ [$ +0.163, +0.302$] & $<0.001$ \\
CAGR & $-0.62$ [$ -1.18, -0.01$] & $0.221$ & $+1.58$ [$ +1.18, +1.99$] & $<0.001$ \\
Turnover & $-0.46$ [$ -2.04, +1.14$] & $1.000$ & $-11.45$ [$ -12.67, -10.11$] & $<0.001$ \\
Drawdown & $+1.06$ [$ +0.48, +1.64$] & $0.007$ & $+0.12$ [$ -0.56, +0.80$] & $1.000$ \\
Entropy ratio & $-0.051$ [$ -0.091, -0.008$] & $0.136$ & $+0.010$ [$ -0.021, +0.050$] & $1.000$ \\
Concentration & $-0.049$ [$ -0.080, -0.019$] & $0.018$ & $+0.062$ [$ +0.036, +0.084$] & $<0.001$ \\
\bottomrule\end{tabular}\end{table}

\subsection{Regime-conditioned experience limits negative adaptation}
\begin{figure}[!htbp]
\centering\includegraphics[width=\textwidth]{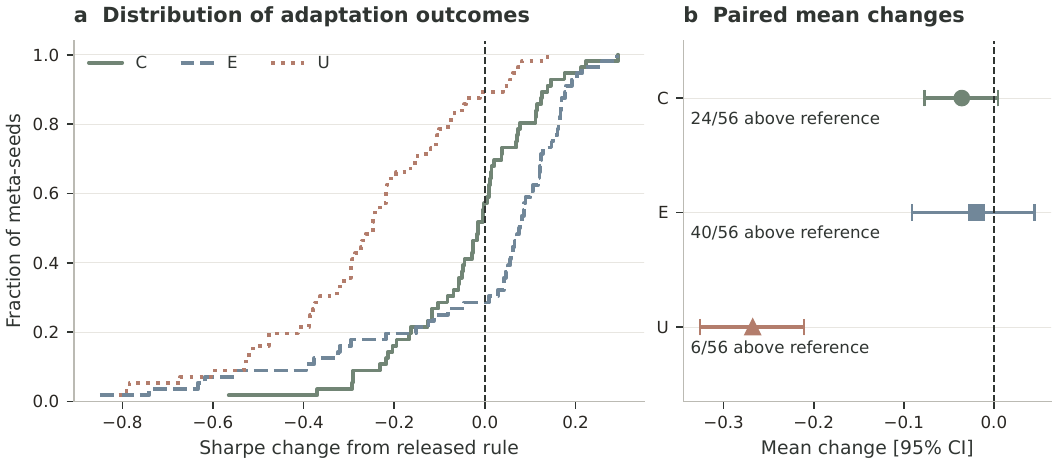}
\caption{Adaptation relative to released Disco103. \textbf{a:} empirical
cumulative distributions of each arm's Sharpe difference from the released
reference, with every meta-seed retained. Values to the right of zero exceed the
reference. \textbf{b:} paired means and recorded 95\% bootstrap intervals;
annotations count the seeds above the reference. The same released comparator
is used for E, which itself starts from random initialization.}
\label{fig:reference}
\end{figure}

Comparing each adapted arm with released Disco103 clarifies the source of the
C$-$U gain. The released rule is evaluated through the same procedure, with a
mean Sharpe of 0.457. Pooled adaptation lowers Sharpe by $0.268$
($[-0.326,-0.211]$, $p=1\times10^{-5}$), and 50 of 56 meta-seeds fall below
the reference. C stays substantially closer to the released level, with a mean
difference of $-0.036$ ($[-0.077,+0.004]$, $p=0.093$).
Figure~\ref{fig:reference} shows both the full seed distribution and the paired
mean differences.

Regime-conditioned experience sharply reduces the negative adaptation
observed under pooling: the mean Sharpe loss against released Disco103
falls from 0.268 to 0.036. The SOTA source rule therefore provides both
the initialization and an informative transfer reference.
Arm E has a mean difference of $-0.019$
($[-0.090,+0.045]$, $p=0.592$) against the same reference. E exceeds it in
40 of 56 seeds, compared with 24 for C and six for U; its negative mean alongside
a positive majority reflects the lower tail of its seed distribution. The
empirical cumulative distributions make that asymmetry visible.

\subsection{Disco103 initialization and structured experience accelerate learning}
\label{sec:training-progress}
The training histories reveal a clear effect from each design choice.
Mean late-minus-early reward is 147.50 bp for C, 60.36 bp for E, and
19.63 bp for U. C$-$E improves by $+87.14$ bp
($[75.75,98.19]$; Holm-adjusted sign-flip $p=2.0\times10^{-5}$), positive in
54 of 56 pairs. C$-$U improves by $+127.87$ bp
($[122.60,131.92]$; $p=2.0\times10^{-5}$), positive in all 56 pairs.
Both the source initialization and structured experience shape the optimization
trajectory at the same finance-side budget.

\begin{figure}[!htbp]
\centering\includegraphics[width=\textwidth]{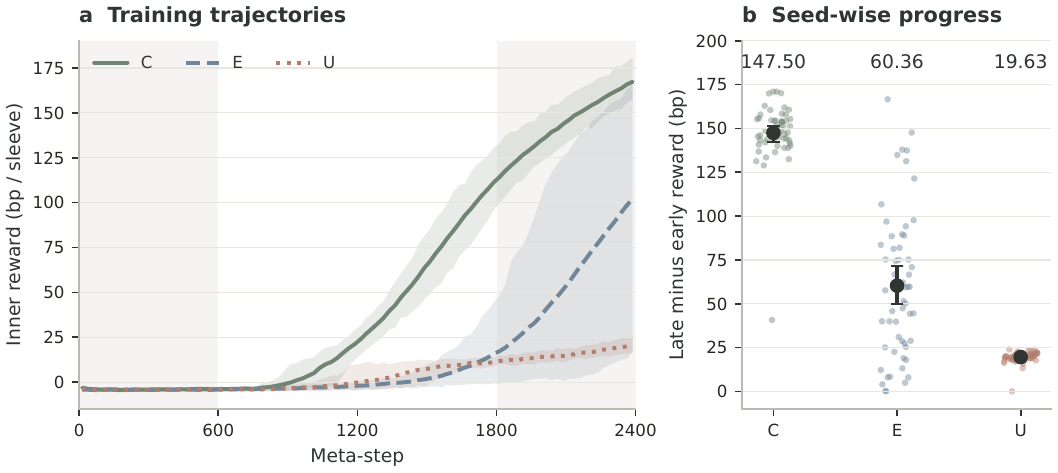}
\caption{Training progress over 2{,}400 meta-steps. \textbf{a:} each line is the
mean across 56 meta-seeds after non-overlapping 25-step averaging for display;
shading spans the 10th--90th percentiles across those seeds. Gray windows mark
steps 1--600 and 1801--2400. \textbf{b:} late-minus-early improvement from the
unbinned histories, with every seed shown and recorded mean bootstrap intervals
in black. These are training rewards, in basis points of net sleeve return.}
\label{fig:learning}
\end{figure}

\begin{figure}[!htbp]
\centering\includegraphics[width=\textwidth]{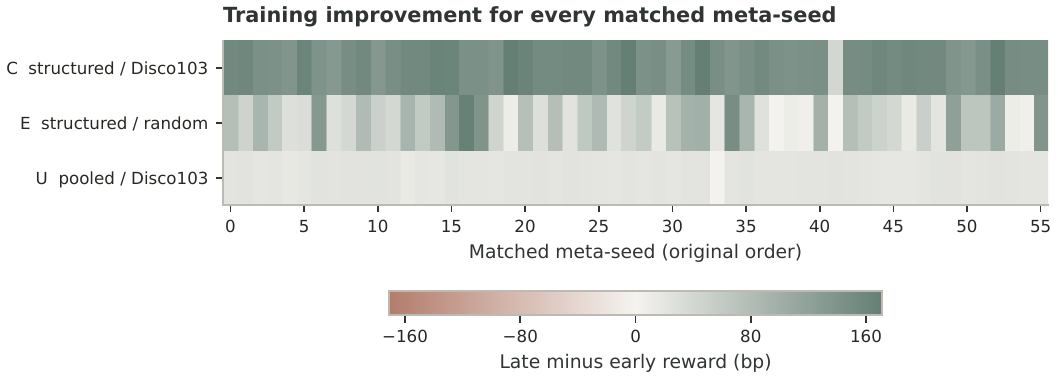}
\caption{Run-level training improvement. Each cell is one arm and one meta-seed,
calculated from the raw early and late windows in Equation~\ref{eq:trajectory}.
Columns preserve seed identities 0--55 across all three arms. The common color
scale is centered at zero; no seeds are omitted or reordered by performance.}
\label{fig:seedmap}
\end{figure}

Figure~\ref{fig:learning} shows the development of these gains. The structured
Disco103 arm rises earlier, the random-initialized structured arm shows greater
dispersion across seeds, and the pooled arm remains at a lower reward level.
The seed heatmap in Figure~\ref{fig:seedmap} complements the mean curves by
displaying all run-level improvements in their original seed order. It makes
the broad consistency of C and the variation in E visible. Reading these
training results alongside the held-out
contrasts separates faster objective optimization from the financial outcomes
of the final adapted rule.

\subsection{Task-specific RL references and return accounting}
\begin{figure}[!htbp]
\centering\includegraphics[width=\textwidth]{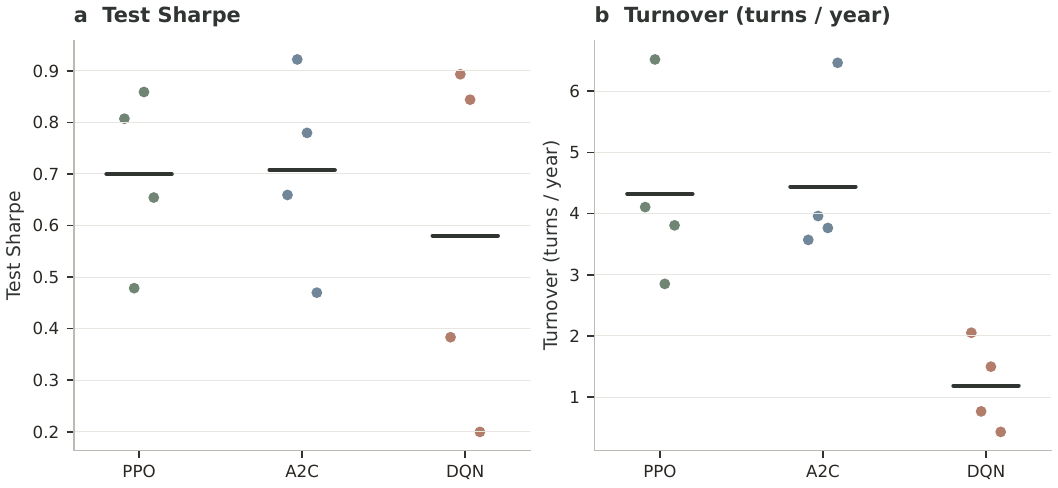}
\caption{Conventional RL on the same financial substrate. Each point is one of
four training seeds; horizontal black marks are the method means. Panels show
test Sharpe and annual turnover. The points show training-seed dispersion on the common test history.}
\label{fig:baselines}
\end{figure}

Table~\ref{tab:baselines} reports the conventional RL results that accompany the
three-arm experiment. PPO, A2C, and DQN reach mean test Sharpes of 0.700,
0.708, and 0.580, respectively. Figure~\ref{fig:baselines} displays all four
training seeds for each method, including their turnover. These task-specific policies have higher Sharpe point estimates on this
test path. They locate the financial performance of the adapted rules
alongside standard policy-learning methods. The 56-triplet experiment
addresses the complementary algorithmic question of how initialization
and experience allocation change a shared self-discovered-rule system.

The deterministic controls inspect the same financial substrate. A 21-bar
reversal signal has Sharpe $-0.191$ with a market-path bootstrap interval
$[-1.09,+0.75]$; the low-volatility signal has Sharpe $-0.583$ with interval
$[-1.55,+0.34]$. Both map their signals to the same three actions by tercile.
The constant-long control yields $-0.01\%$ CAGR with annualized volatility
$0.02\%$, as expected from cross-sectional centering and the initial position
cost. Its near-zero return validates the accounting convention directly.

\begin{table}[!htbp]
\centering\small
\caption{Conventional RL and deterministic controls on the ten-bar substrate.
RL values average four training seeds with 2{,}784{,}000 transitions per seed.
CAGR and drawdown are percentages; turnover is annual one-way notional turns.
The constant-long accounting check uses return because its mean and
volatility are both near zero. RL rows are four-seed reference levels;
the paired meta-learning inference is reported separately.}
\label{tab:baselines}
\begin{tabular}{lrrrrr}\toprule
Method & Seeds & Sharpe & CAGR (\%) & Max DD (\%) & Turnover\\\midrule
PPO & 4 & 0.700 & 5.25 & $-12.26$ & 4.32\\
A2C & 4 & 0.708 & 5.21 & $-10.50$ & 4.44\\
DQN & 4 & 0.580 & 1.58 & $-3.97$ & 1.19\\\midrule
Reversal (21) & -- & $-0.191$ & $-1.20$ & $-9.40$ & 14.73\\
Low volatility & -- & $-0.583$ & $-4.60$ & $-29.97$ & 3.20\\
Constant long & -- & $-0.468$ & $-0.01$ & 0.00 & 0.22\\\bottomrule
\end{tabular}
\end{table}

\subsection{Trading behavior persists across decision intervals}
The five-bar family provides 16 matched triplets and an independent twelve-test
held-out family. Its training contrasts retain the main direction: C$-$E is
$+69.16$ bp ($[53.03,82.35]$) and C$-$U is $+70.96$ bp
($[54.83,83.79]$), both with $p_H=0.00024$ and positive in 14 of 16 seeds.

\begin{figure}[!htbp]
\centering\includegraphics[width=\textwidth]{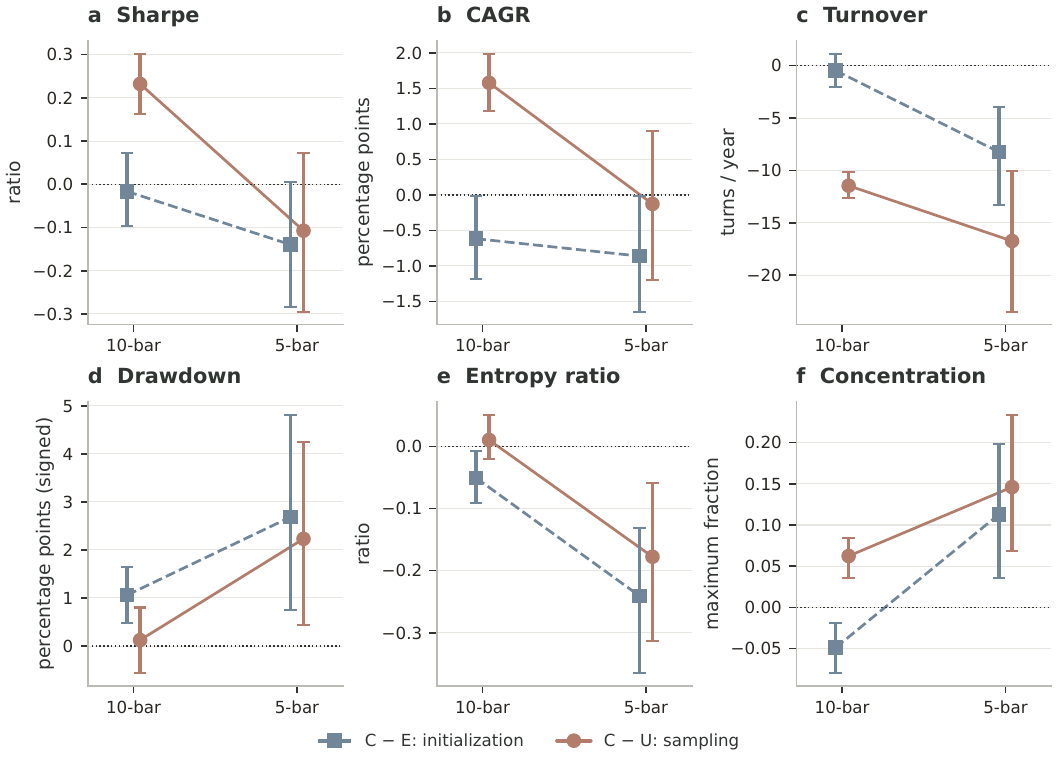}
\caption{Conditional effects at ten and five bars. Lines connect the two
measured intervals for each contrast; error bars are recorded 95\% paired
bootstrap intervals. The ten-bar family contains 56 matched triplets and the
five-bar family 16, with separate global Holm corrections. Turnover uses the
appropriate annualization ($P=25$ and $50$); its scale describes annual trading
under each decision schedule. CAGR and drawdown use percentage points.}
\label{fig:frequency}
\end{figure}

The strongest recurring held-out effect is lower turnover under structured
sampling. U turns its book 22.12 times per year, compared with 5.40 for C.
The paired C$-$U difference is $-16.73$ ($[-23.46,-10.04]$;
$p_H=0.004$), negative in 15 of 16 pairs. Maximum action fraction again rises,
by $+0.146$ ($[+0.068,+0.233]$; $p_H=0.009$), positive in 14 pairs.
Figure~\ref{fig:frequency} places these results alongside the ten-bar effects.

Return differences depend on the interval. At five bars, C$-$U Sharpe is
$-0.107$ ($[-0.295,+0.071]$; $p_H=0.57$) and CAGR is $-0.0013$
($p_H=0.82$). The replicated signal is behavioral: annual turnover is about 76\% lower
under structured experience, with higher action concentration. Return
estimates at this interval have broader paired intervals spanning zero.
Entropy ratio decreases by $-0.240$ for C$-$E
($[-0.365,-0.131]$; $p_H=0.005$) and by $-0.178$ for C$-$U
($[-0.313,-0.059]$; $p_H=0.09$). Drawdown magnitude is smaller for C in both
contrasts, with neither surviving the global correction.

Initialization also leaves an interval-dependent behavioral signature.
C$-$E turnover decreases by $-8.24$ at five bars
($[-13.26,-3.96]$; $p_H=0.014$), while its concentration contrast changes
from $-0.049$ at ten bars to $+0.113$ at five bars. Its Sharpe contrast is
negative at both intervals. These observations locate the recurring sampler
effect in trading behavior and identify the decision interval as a relevant
condition for return transfer.

\subsection{Regime withholding locates the transfer sensitivity of the prior}
The withheld-regime experiment changes task support beyond the calendar holdout.
For each momentum- or volatility-withheld split, six paired meta-seeds compare
C with E. The withheld momentum contrast is $+0.203$ Sharpe
($[-0.077,0.450]$, exact $p=0.188$). The withheld volatility contrast is
$-0.214$ ($[-0.290,-0.143]$, exact $p=0.031$), negative in all six pairs.
The contrasting directions identify volatility support as a concrete
sensitivity of the game-derived prior: removing that support favors random
initialization in all six matched pairs.

\begin{figure}[!htbp]
\centering\includegraphics[width=\textwidth]{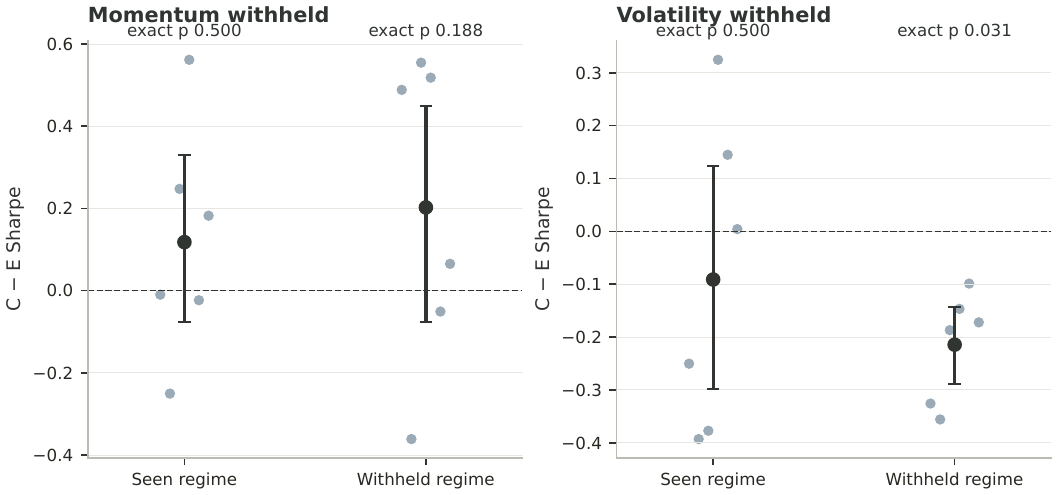}
\caption{Initialization transfer under regime withholding. Panels compare
momentum and volatility withholding. Each point is a paired C$-$E Sharpe
difference; black markers show the mean and recorded 95\% bootstrap interval
across six meta-seeds. Annotations are exact two-sided sign-flip $p$ values for
the displayed contrasts. The family includes C and E.}
\label{fig:regime}
\end{figure}

Figure~\ref{fig:regime} displays the seen and withheld conditions with every
pair visible. This C/E stress test locates which changes in target support alter
initialization transfer. Extending the same support interventions to C/U
would test the corresponding dependence of experience organization.

\section{Trading Persistence and the Economics of Friction}
\label{sec:financial}

The complete trajectories connect lower turnover to observable decisions.
This evaluation uses 16 matched final-rule triplets, two new inner-learning
seeds per rule, and 114 common ten-bar test periods per policy.
All summaries first average within meta-seed; C, E, and U therefore each
contribute 16 independent training-seed units. The underlying 96 policies
provide 10,944 policy-period records and 393,984 asset-period records.
Table~\ref{tab:financial-levels} summarizes their economic profile.

\begin{table}[!htbp]\centering\small
\caption{Complementary financial levels. Each arm averages 16 meta-seeds after two inner-evaluation seeds per rule. Unless stated otherwise, costs are 5 bp. Risk and shape rows are descriptive; Table~\ref{tab:financial-contrasts} gives the fixed inference family.}
\label{tab:financial-levels}
\begin{tabular}{lrrr}\toprule
Metric & C & E & U\\\midrule
Sharpe, 5 bp & $0.4447$ & $0.4710$ & $0.2483$\\
Sharpe, 20 bp & $0.2703$ & $0.3440$ & $-0.2274$\\
CAGR (\%), 5 bp & $2.504$ & $3.543$ & $1.214$\\
Annual one-way turnover & $6.130$ & $5.324$ & $17.306$\\
Arithmetic break-even cost (bp) & $160.78$ & $105.22$ & $13.12$\\
Direct-reversal rate (\%) & $11.63$ & $8.65$ & $34.29$\\
Same-action rate (\%) & $87.67$ & $87.95$ & $65.32$\\
Flat-slot share (\%) & $7.23$ & $4.12$ & $0.31$\\
Completed holding spell (decisions) & $11.78$ & $7.69$ & $2.85$\\
Sortino & $0.7012$ & $0.7383$ & $0.3881$\\
Initial-equity-anchored Calmar & $0.2939$ & $0.3087$ & $0.1893$\\
Anchored maximum drawdown (\%) & $-9.883$ & $-11.958$ & $-9.369$\\
Loss VaR95 (\%) & $1.851$ & $2.252$ & $1.762$\\
Loss ES99 (\%) & $2.936$ & $3.823$ & $3.243$\\
Skewness & $-0.0125$ & $-0.1004$ & $-0.3818$\\
Excess kurtosis & $0.5682$ & $0.3280$ & $1.0722$\\
\bottomrule\end{tabular}\end{table}
\begin{table}[!htbp]\centering\small
\caption{Complete complementary financial contrasts, $n=16$. Values are mean differences and pointwise 95\% paired-bootstrap intervals. One Holm correction covers all twelve exact sign-flip tests. pp denotes percentage points.}
\label{tab:financial-contrasts}
\begin{tabular}{llrr}\toprule
Endpoint & Contrast & Mean [95\% CI] & $p_H$\\\midrule
Sharpe, 20 bp & C$-$E & $-0.0737\ [-0.3391,+0.2289]$ & $1.0000$\\
Sharpe, 20 bp & C$-$U & $+0.4978\ [+0.2706,+0.6875]$ & $0.0115$\\
Break-even cost (bp) & C$-$E & $+55.5551\ [-31.3070,+158.5936]$ & $1.0000$\\
Break-even cost (bp) & C$-$U & $+147.6614\ [+70.7037,+236.4811]$ & $0.00183$\\
Direct reversals (pp) & C$-$E & $+2.9837\ [-1.4780,+7.7587]$ & $1.0000$\\
Direct reversals (pp) & C$-$U & $-22.6562\ [-27.0043,-17.6807]$ & $0.000732$\\
Same-action rate (pp) & C$-$E & $-0.2819\ [-7.4200,+9.2260]$ & $1.0000$\\
Same-action rate (pp) & C$-$U & $+22.3436\ [+17.4916,+26.6755]$ & $0.000732$\\
Flat share (pp) & C$-$E & $+3.1044\ [-5.2724,+12.3280]$ & $1.0000$\\
Flat share (pp) & C$-$U & $+6.9155\ [+1.0226,+14.4768]$ & $0.2285$\\
Active slots & C$-$E & $-1.1176\ [-4.4381,+1.8981]$ & $1.0000$\\
Active slots & C$-$U & $-2.4896\ [-5.2116,-0.3681]$ & $0.2285$\\
\bottomrule\end{tabular}\end{table}

\subsection{Lower turnover preserves return as costs rise}
\label{sec:cost}

For fixed actions, let $G_t$ be gross cross-sectional portfolio return and
$\tau_t=N^{-1}\sum_i|p_{i,t}-p_{i,t^-}|$ one-way turnover. At cost $c$ in basis
points,
\begin{equation}
R_t(c)=G_t-10^{-4}c\tau_t,\qquad
\mu_{\mathrm{ann}}(c)=P\overline G-10^{-4}cT_{\mathrm{ann}},
\quad T_{\mathrm{ann}}=P\overline\tau .
\label{eq:cost-curve}
\end{equation}
The cost slope is $\partial\mu_{\mathrm{ann}}/\partial c=-10^{-4}T_{\mathrm{ann}}$:
each additional basis point reduces annual arithmetic return, in basis points,
by the annual turnover. This gives a direct economic interpretation of the behavior learned
under the shared 5 bp training reward.

The original 56-triplet experiment already quantifies this effect from its
672 policy-level scalars. Recovering arithmetic return as Sharpe times
annualized volatility gives a C$-$U gross-return difference of 1.039 percentage
points, with paired interval $[0.662,1.425]$. The net difference grows to
3.33 percentage points at 20 bp. This calculation evaluates each policy before
averaging, preserving the covariance between its return and turnover.
Appendix~\ref{app:accounting} gives the full cost and ratio diagnostics.

\begin{figure}[!htbp]
\centering\includegraphics[width=\textwidth]{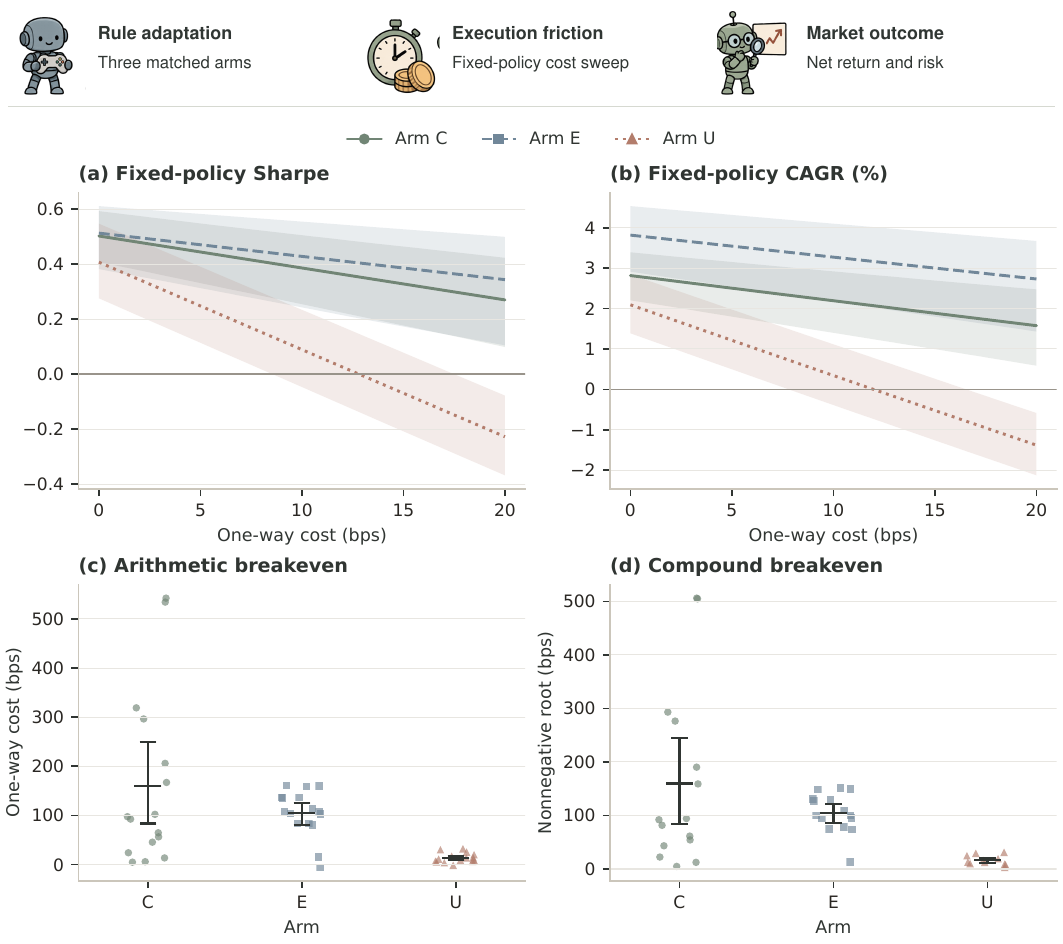}
\caption{Cost sensitivity of the 96 complementary policies, aggregated over
16 matched meta-seeds. Positions are held fixed while the original linear
one-way cost is varied. Sharpe, arithmetic return, and compound growth are
recomputed from each trajectory. Bands are pointwise 95\% seed-bootstrap
intervals. The threshold distribution uses policy-level arithmetic break-even
costs averaged within meta-seed; the displayed mean averages those policy thresholds.}
\label{fig:cost}
\end{figure}

The complementary trajectories permit Sharpe and compound growth to be
recomputed at every point on the cost grid
(Figure~\ref{fig:cost}). Mean C/U Sharpe is 0.503/0.408 at zero cost,
0.445/0.248 at 5 bp, and 0.270/$-0.227$ at 20 bp. At the final cost point,
the paired difference is $+0.4978$ ($[0.2706,0.6875]$; $p_H=0.01154$).
Mean compound growth at 20 bp is 1.576\% for C and $-1.379$\% for U.
C's mean compound growth exceeds U's at all 81 evaluated cost points
from 0 to 20 bp; each arm's mean declines as costs increase.
The cost curve therefore turns the difference in trading activity into an
increasing advantage in net outcomes. E has mean Sharpe 0.344 and compound
growth 2.731\% at 20 bp; all six complementary C$-$E tests have $p_H=1$.

The arithmetic decomposition is especially transparent. In the complementary
sample, C$-$U gross return is $+0.7516$ percentage points per year. Lower
turnover adds $+0.5588$ points at 5 bp, producing a $+1.3104$ point net
difference. At 20 bp the total reaches $+2.9867$ points.
The two terms identify the sources of the net-return advantage:
higher gross return and lower execution cost.

The arithmetic break-even cost measures the friction tolerance of each
frozen action trajectory. For $\overline\tau>0$, it is
\begin{equation}
c_{\mathrm{BE}}=10^4\frac{\overline G}{\overline\tau}.
\label{eq:breakeven}
\end{equation}
The mean of the policy-level thresholds, averaged within meta-seed, is
160.78 bp for C and 13.12 bp for U. Their paired difference is
$147.661$ bp ($[70.704,236.481]$; $p_H=0.001831$). The corresponding
meta-seed medians are 95.01 and 10.47 bp; E has mean 105.22 and median
108.20 bp. The mean threshold is more than twelve times larger under structured
experience. Figure~\ref{fig:cost} shows the full distribution behind this
margin for execution costs. Equation~\ref{eq:breakeven} defines the
analytical threshold, and the 0--20 bp curves show the evaluated cost range.

\subsection{Persistent positions account for the trading difference}
\label{sec:behavior}

Direct long--short reversals charge two units of one-way turnover. Their
frequency falls from 34.29\% in U to 11.63\% in C, a 66.1\% relative
reduction. The paired effect is $-22.656$ percentage points
($[-27.004,-17.681]$; $p_H=0.000732$). Same-action persistence rises
from 65.32\% to 87.67\%, a $+22.344$ point difference
($[17.492,26.675]$; $p_H=0.000732$). These two endpoints identify fewer
costly direction changes as the prominent execution signature.

\begin{figure}[!htbp]
\centering\includegraphics[width=\textwidth]{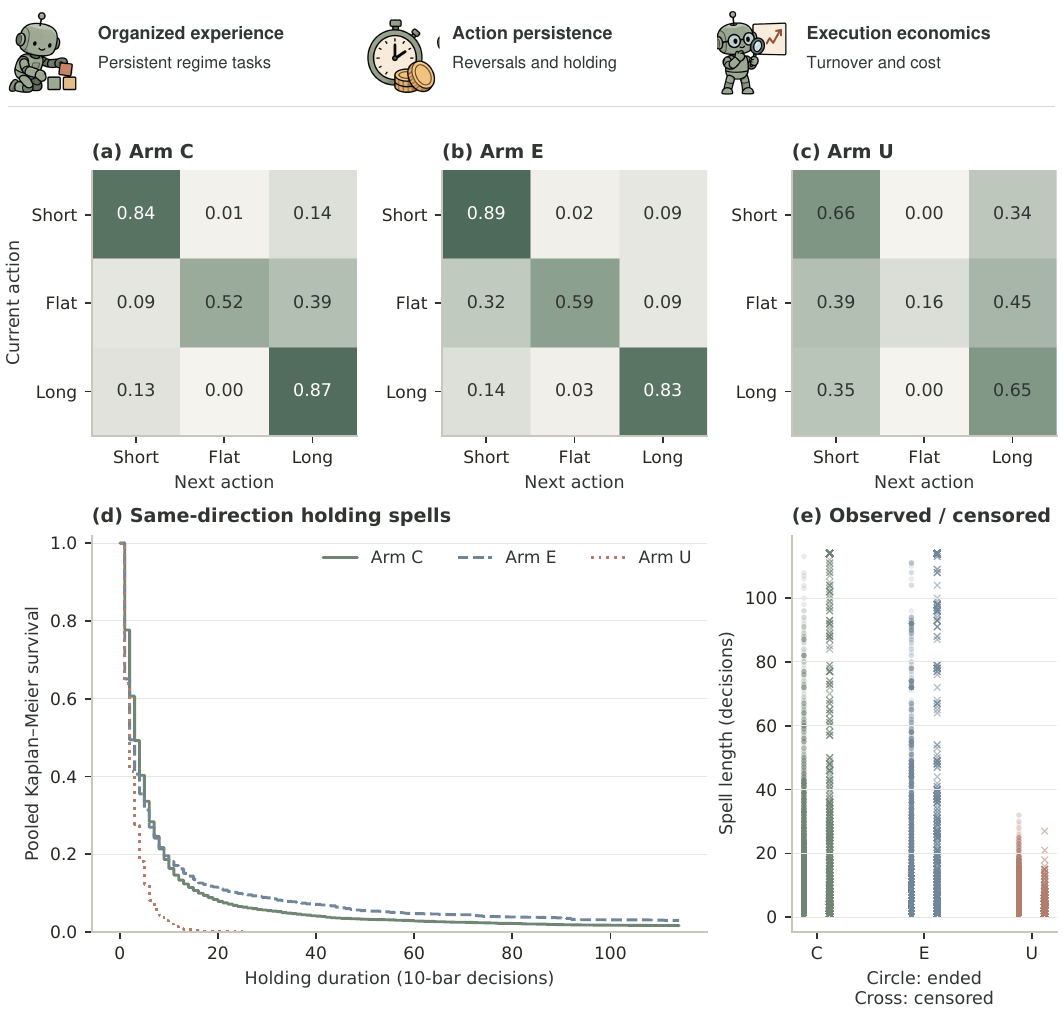}
\caption{Action transitions and holding durations in the complementary
evaluation. Transition probabilities average defined policy-level rows within
meta-seed and then across seeds. Flat-origin rows are defined for 9/11/14
C/E/U meta-seeds; direction-origin rows use their recorded valid denominators.
The completed-spell summaries use equal policy/seed weighting. Pooled
Kaplan--Meier curves describe duration shape with right censoring; they use
event weighting and consequently target a different summary from the
equally weighted completed-spell means.}
\label{fig:behavior}
\end{figure}

The conditional transition matrices separate direction persistence from
remaining flat (Figure~\ref{fig:behavior}). C retains a short position with
probability 0.843 and a long position with probability 0.869; U's corresponding
probabilities are 0.659 and 0.647. For E they are 0.890 and 0.830.
The unconditional stay rate includes flat-to-flat transitions, whereas these
two conditional rows describe nonzero positions directly. Initial entry
from an all-flat book contributes to costs and is excluded from the
transition-probability denominator.

Completed same-direction, nonzero holding spells average 11.78 decisions for
C, 7.69 for E, and 2.85 for U, under equal policy and meta-seed weighting.
At ten bars per decision, C/U correspond to about 118/28 trading bars, a
4.13-fold difference in the completed-spell mean. The survival curves retain
right-censored spells at the test endpoint and display the distribution of
durations. Appendix~\ref{app:behavior} specifies the aggregation and censoring.

Flat asset slots occupy 7.23\% of C's observations, 4.12\% of E's, and
0.31\% of U's. C$-$U is $+6.916$ percentage points, with $p_H=0.2285$;
the corresponding active-count comparison has the same corrected value.
Direction persistence is the dominant execution change. Flat participation
adds a second behavioral dimension, with its complete contrast in
Table~\ref{tab:financial-contrasts}.

\subsection{Trading persistence extends across market states}
\label{sec:regime-slices}

C retains lower trading activity in every measured volatility-by-momentum
state. Its mean period turnover ranges from 0.208 to 0.300, versus
0.645--0.748 in U. The difference also persists across adjacent state
transitions: in 71 unchanged-state periods and 42 changed-state periods,
C turnover is 0.242 and 0.235, while U is 0.692 and 0.685.
The C$-$U difference is approximately $-0.450$ in both slices.
This establishes persistence of the low-turnover profile through observed
regime changes; the similar differences locate it across both types of period.

\begin{figure}[!htbp]
\centering\includegraphics[width=\textwidth]{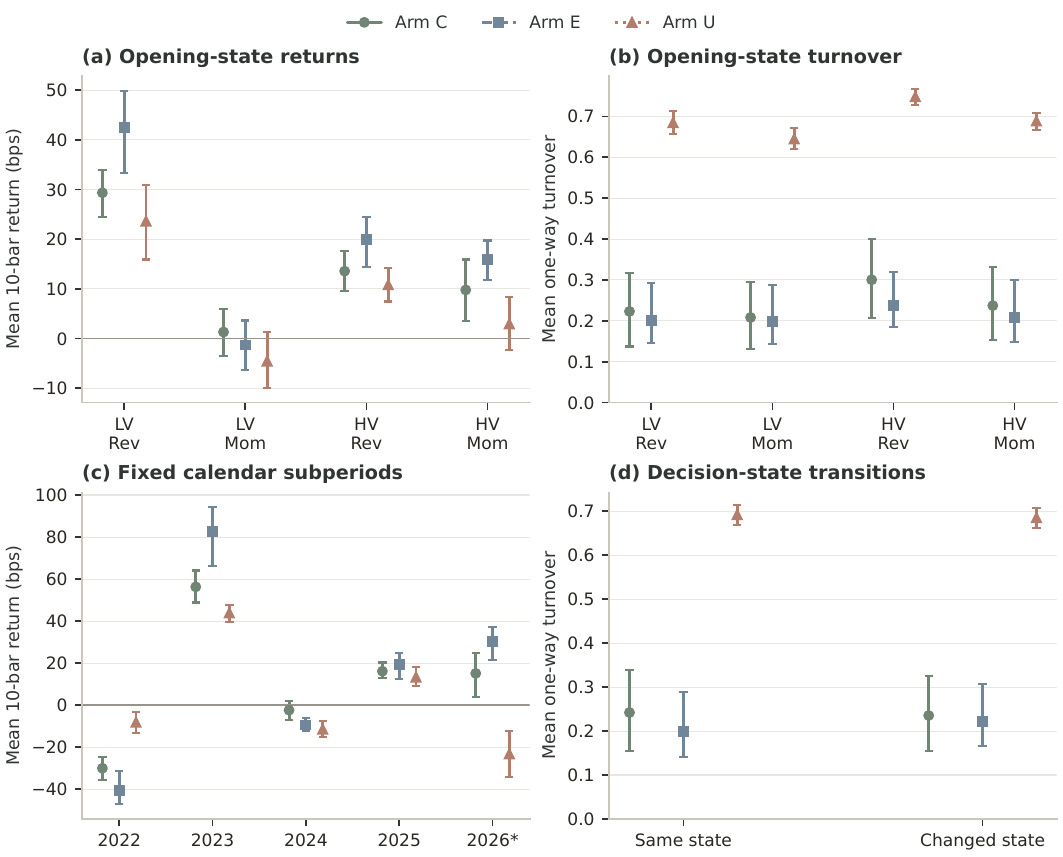}
\caption{Opening-state, calendar-year, and state-transition slices. State labels
use information available at opening, with volatility thresholds fixed on
training dates. All arms share the same calendar periods. Annual labels use
the ending year of the ten-bar period; 2026 is partial. Intervals are
descriptive seed-bootstrap intervals within each slice. The first test
period has no preceding state and is excluded from the switch comparison.}
\label{fig:regime-slices}
\end{figure}

Net-return point estimates favor C over U in all four opening-state groups,
which contain 13, 34, 33, and 34 common periods. Fixed calendar slices show
where those gains arise (Figure~\ref{fig:regime-slices}). C$-$U is negative
in 2022 and positive in 2023, 2024, 2025, and the observed part of 2026.
In 2024 both arms lose on average, with the smaller loss in C. The complete
year table in Appendix~\ref{app:financial-slices} preserves these levels.
The 2022 contrast also has a clear macroeconomic setting. The Federal
Reserve's rapid tightening brought the federal funds target range to
4.25--4.50\% by December, while balance-sheet runoff began in June,
marking a sharp shift toward monetary restraint~\citep{fed2022december,fed2022runoff}.
An economic interpretation is that such a shift can create headwinds for
persistent exposures: longer holding spells save execution costs, but also
leave positions exposed for longer when the market reprices the prevailing
regime. Read alongside C's measured technology-versus-defensive-stock tilt
(Section~\ref{sec:exposure}), the 2022 result motivates adapting the duration
of commitment to macroeconomic transitions. The broader lesson is to combine
economical trading with timely regime reassessment; the subsequent annual
slices show how the return advantage changes as that market setting evolves.

\subsection{Downside-adjusted return and distribution shape}
\label{sec:risk}

Structured experience improves downside-adjusted return and changes the
shape of the realized return distribution.
With a zero target and the full-sample lower partial second moment,
mean Sortino is 0.7012 in C and 0.3881 in U, an 80.7\% descriptive increase.
Calmar based on equity anchored at initial capital is 0.2939 versus 0.1893,
a 55.2\% increase. E's corresponding ratios are 0.7383 and 0.3087.
These summaries complement Sharpe by scaling return against downside
variation and drawdown magnitude, respectively.

\begin{figure}[!htbp]
\centering\includegraphics[width=\textwidth]{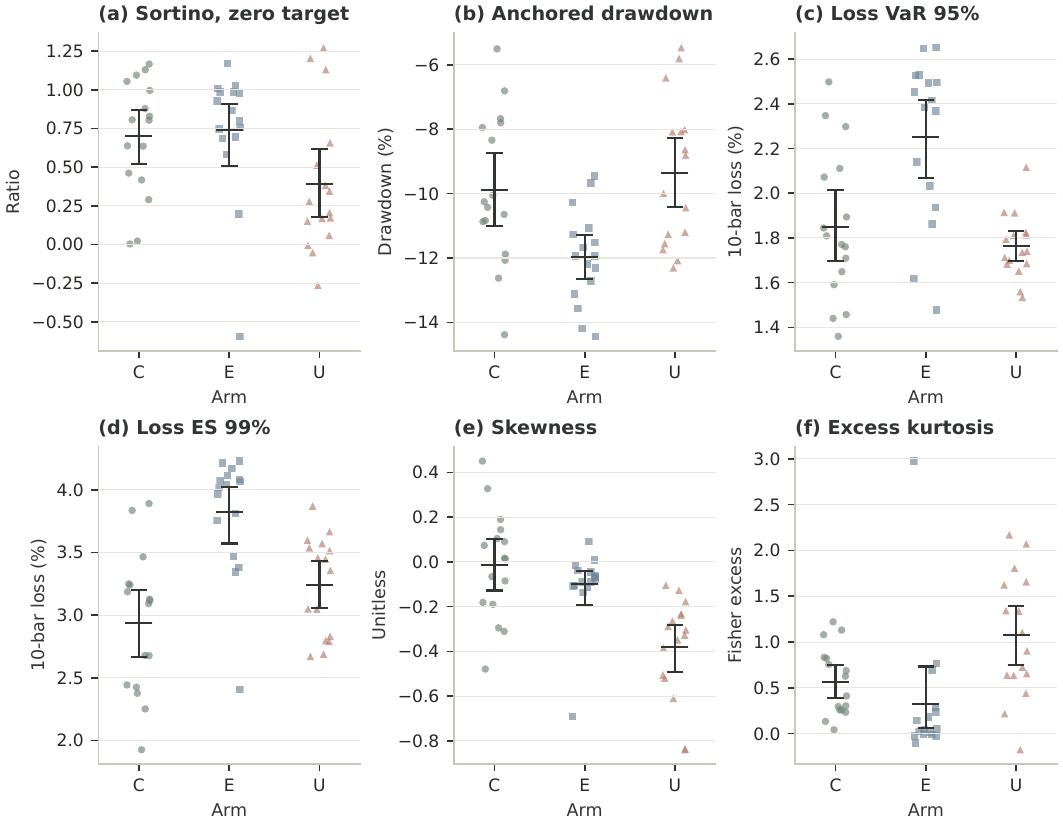}
\caption{Downside ratios, empirical tail losses, and return shape at 5 bp.
All summaries are formed from policy-level metrics and averaged within
meta-seed. Sortino uses the full-sample lower partial second moment;
drawdown and Calmar include initial equity 1. Each policy has 114 decision
returns, so the empirical 95\% and 99\% tail averages use six and two
worst returns. Intervals describe seed variation on the common market path;
these outcomes are outside the fixed twelve-test financial family.}
\label{fig:risk}
\end{figure}

C's mean return skewness is $-0.0125$, compared with $-0.3818$ in U;
mean excess kurtosis is 0.5682 versus 1.0722. Thus the observed C
distribution is less left-skewed and has lower excess kurtosis on average.
Figure~\ref{fig:risk} displays these changes alongside tail losses and
drawdowns. C's anchored maximum drawdown is $-9.88$\%, versus $-9.37$\%
for U, and its 95\% loss VaR is 1.851\% versus 1.762\%.
The 99\% empirical expected shortfall is 2.936\% versus 3.243\%.
The distribution is less negatively skewed, its most extreme empirical
loss average is smaller, and the return earned per unit of downside
variation and drawdown is higher. The complete loss levels in
Table~\ref{tab:financial-levels} distinguish these changes.

Anchoring equity at 1 makes the first trading cost part of the drawdown
history. This convention gives a well-defined comparison for policies with
little subsequent turnover. Appendices~\ref{app:accounting} and~\ref{app:risk} specify the anchoring,
order-statistic, and moment estimators used for these descriptive summaries.

\subsection{Cross-sectional exposure and interpretable asset preferences}
\label{sec:exposure}

Cross-sectional centering has an exact portfolio interpretation. Let
$H^{\mathrm{raw}}_{i,t}$ be the ten-bar arithmetic sum of raw asset returns.
For the fully observed 36-asset test panel,
\begin{equation}
G_t=\frac1N\sum_i p_{i,t}
(H^{\mathrm{raw}}_{i,t}-\overline H^{\mathrm{raw}}_t)
=\sum_i q_{i,t}H^{\mathrm{raw}}_{i,t},\quad
q_{i,t}=\frac{p_{i,t}-\overline p_t}{N},\quad \sum_iq_{i,t}=0.
\label{eq:effective-exposure}
\end{equation}
The gross-return functional therefore removes a common additive return across
all assets. It evaluates relative cross-sectional positioning. Its factor exposure is determined by the asset composition, with market
loading given by $\sum_iq_i\beta_i$ for asset betas $\beta_i$. Costs remain attached to the executed slot changes
$\tau_t$ in Equation~\ref{eq:cost-curve}.

This distinction also clarifies concentration. For $K_t$ nonzero slots, the
absolute-slot Herfindahl index is $1/K_t$. The corresponding index of the
nonzero $q$ coefficients measures a different distribution.
C/U conditional mean $q$-HHI is 0.03754/0.03020, while mean
$\sum_i|q_i|$ is 0.8061/0.9318. C has more concentrated nonzero
coefficients at a smaller overall coefficient scale.
Appendix~\ref{app:exposure} reports the complete C/E/U diagnostics and
their conditioning sets.

\begin{figure}[!htbp]
\centering\includegraphics[width=\textwidth]{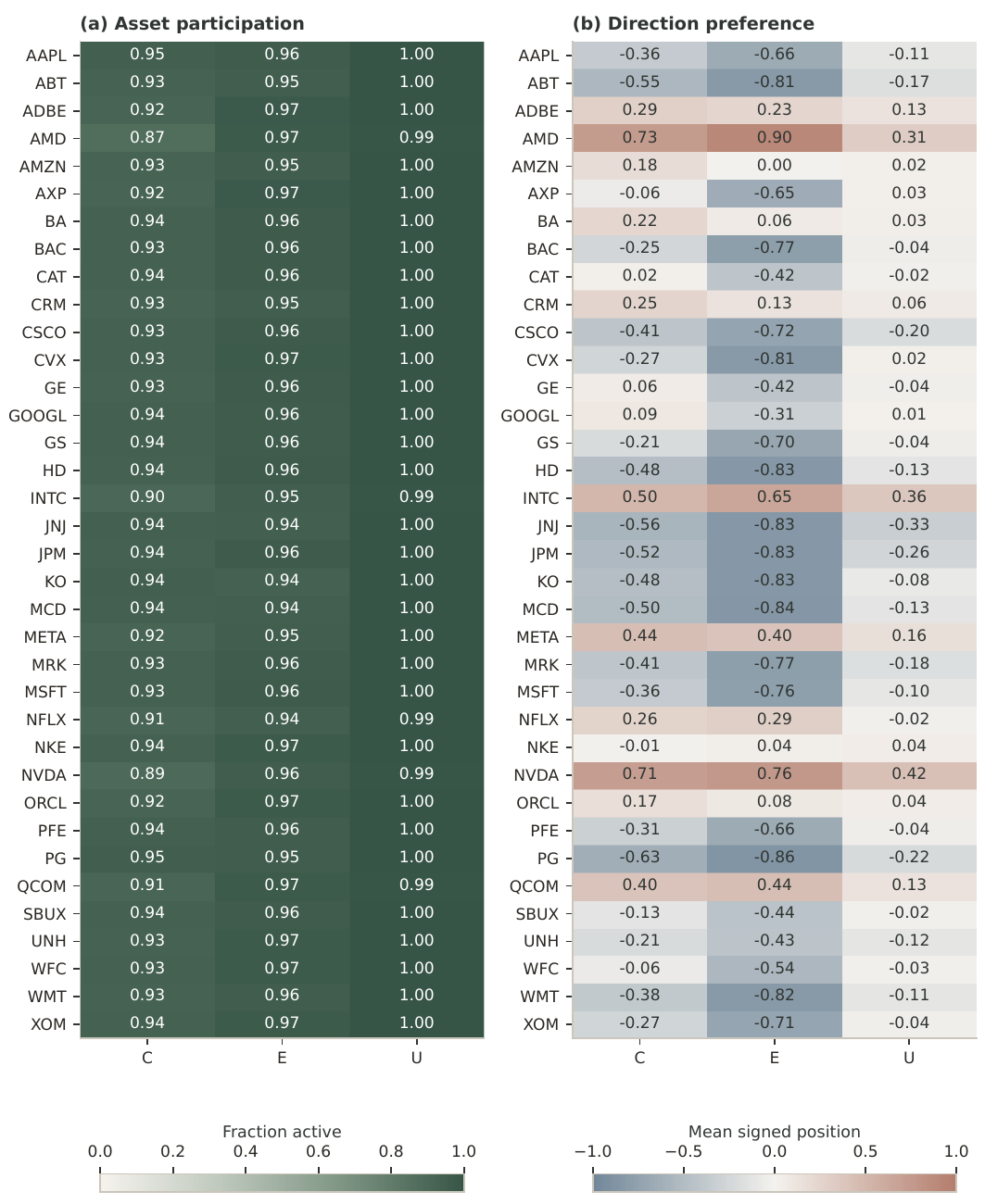}
\caption{Asset participation and direction preferences for all 36 equities.
Rows preserve the fixed asset universe and columns preserve C/E/U identities.
Participation measures nonzero slot frequency; mean position is the signed
average of short/flat/long actions. Both are averaged within policy and
meta-seed. Positions refer to fixed-notional slots against the cross-sectional
benchmark; Equation~\ref{eq:effective-exposure} supplies their return-equivalent
coefficients. The pattern describes the realized test policy.}
\label{fig:assets}
\end{figure}

The 36-asset action map makes the directional preference visible
(Figure~\ref{fig:assets}). C's average slot positions favor AMD ($+0.731$)
and NVDA ($+0.705$) and are short PG ($-0.627$), JNJ, and KO.
This is a recognizable technology-versus-defensive-stock tilt in the
observed sample. NVDA, INTC, and AMD contribute approximately 0.814,
0.484, and 0.446 percentage points of annual net slot-accounted return,
whereas QCOM contributes $-0.314$ points. The full map includes every
asset's participation and signed position; the evidence archive also
retains all asset-level return contributions.

Factor regression provides an independent description of those preferences.
Using arithmetic ten-bar Fama--French five-factor and momentum indices,
C's market loading is 0.1464 (95\% HAC interval $[0.0986,0.1943]$),
compared with 0.0317 ($[-0.0324,0.0959]$) in U.
Model-conditional annual intercepts are 1.182\% for C, 2.257\% for E,
and 1.843\% for U, with all three intervals spanning zero.
Figure~\ref{fig:factors} in Appendix~\ref{app:factors} reports all
coefficients. The positive market loading is consistent with the technology-versus-defensive
tilt in the action map. The factor coefficients characterize that style
exposure alongside the gross-return and execution-cost decomposition.

\section{Geometry and Dynamics of Rule Adaptation}
\label{sec:optimization}

The financial results motivate a concrete optimization question: how does the
same initialized rule change under structured and pooled experience?
We analyze 1,680 checkpoint files covering all 168 runs and 754,778
parameters per rule, together with 403,200 logged meta-steps.
Appendix~\ref{app:geometry} specifies the checkpoint schedule, parameter
groups, and spectral estimators.

\subsection{Structured adaptation moves farther in parameter space}

\begin{figure}[!htbp]
\centering\includegraphics[width=\textwidth]{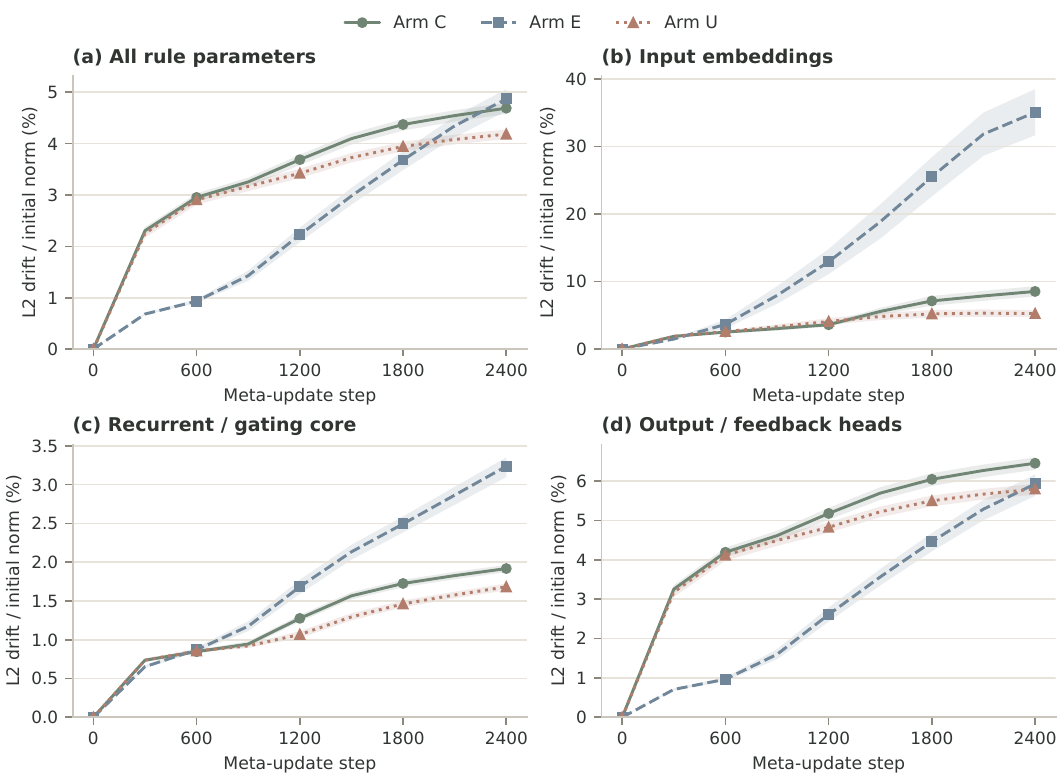}
\caption{Rule displacement over meta-training. Curves use all 56 meta-seeds per
arm and pointwise seed-bootstrap intervals. Each rule and module is normalized
by its own initialization norm. C/U have the same initial tensors; E uses
independent random initialization. Final displacement is measured at step 2400,
and path length joins the stored 300-step checkpoints.}
\label{fig:drift}
\end{figure}

C and U start from identical Disco103 tensors. Relative to that initialization,
C's final $L_2$ displacement is 4.6900\% and U's is 4.1857\%.
The paired difference is $+0.5044$ percentage points
($[0.3564,0.6400]$; geometry-family $p_H=0.000120$), positive in 51 of
56 pairs. C therefore achieves its lower-turnover policy through a larger
change to the rule parameters. Figure~\ref{fig:drift} follows the trajectory
of this change across the full adaptation budget.

The displacement is distributed across modules. Relative movement is
8.529\% versus 5.254\% for input embeddings, 1.918\% versus 1.682\% for the
recurrent and state-gating core, and 6.451\% versus 5.795\% for output and
feedback heads. Each module uses its own initialization norm.
The checkpoint path is also less straight in C: net displacement divided by
the length of the saved-checkpoint path is 0.4990 versus 0.5376.
Appendix~\ref{app:geometry} provides the matrix heatmap and recurrent-gate
decomposition. The module pattern shows distributed adaptation, with distinct
relative scales in the input, memory, and output components.

\subsection{Parameter changes occupy broader singular directions}
\label{sec:spectra}

We distinguish the spectrum of final weights $W$ from that of the learned
change $\Delta W=W_{2400}-W_0$. For singular values $\sigma_j$,
define $\pi_j=\sigma_j/\sum_k\sigma_k$,
$\operatorname{erank}(W)=\exp(-\sum_j\pi_j\log\pi_j)$, and normalized
effective rank $\operatorname{erank}(W)/\min(d_1,d_2)$.
The reported rule summary equally averages five matrices whose smaller
dimension is at least 128. The top-ten energy share instead uses squared
singular values.

C's normalized effective rank of $\Delta W$ is 0.311584, versus 0.276407
in U. The paired difference is $+0.035177$ ($[0.031853,0.038783]$;
$p_H=0.000120$), positive in every one of the 56 pairs.
The top-ten energy share falls from 92.435\% to 90.521\%, a
$-1.913$ percentage-point change ($[-2.135,-1.699]$;
$p_H=0.000120$). Structured experience increases normalized change rank by 12.7\%,
distributing adaptation more broadly across singular directions.

\begin{figure}[!htbp]
\centering\includegraphics[width=\textwidth]{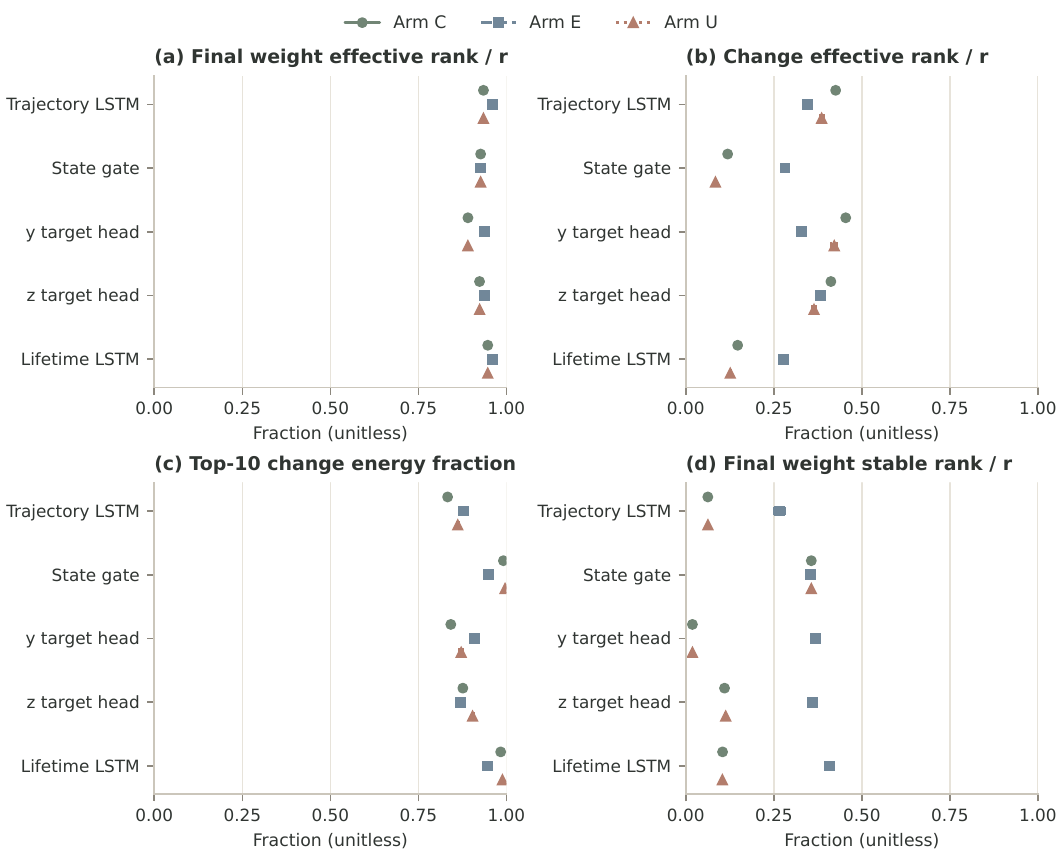}
\caption{Final-weight and parameter-change spectra in five major rule matrices.
Effective rank is the exponential entropy of normalized singular values,
divided by maximum matrix rank. Energy shares use squared singular values.
Global summaries equally weight the five matrix statistics within each
meta-seed. C's changes spread more broadly across singular directions than U's,
while their final-weight spectra remain close. Full paired endpoints appear
in Appendix~\ref{app:geometry}.}
\label{fig:spectra}
\end{figure}

This pattern appears in each of the five major matrices
(Figure~\ref{fig:spectra}). Normalized change rank in the trajectory LSTM
is 0.4256 versus 0.3857, in the lifetime LSTM 0.1473 versus 0.1263,
and in the state gate 0.1189 versus 0.0842. These are changes to the rule's
memory and target-generation components. The full-weight normalized
effective ranks remain close at 0.924507 and 0.924487, showing that the
clearest spectral difference resides in the adaptation increment.
The shared parameterization makes the update spectrum a direct comparison
of how the two experience allocations reshape the same source rule.

\subsection{Learner-gradient magnitudes become more balanced}
\label{sec:gradient-balance}

The outer update averages four learner meta-gradients and applies one shared
Adam optimizer. The log's spread statistic measures the range of their
pre-aggregation magnitudes:
\begin{equation}
S_t=\frac{\max_i\|g_{i,t}\|-\min_i\|g_{i,t}\|}
{\operatorname{mean}_i\|g_{i,t}\|+10^{-12}}.
\label{eq:gradient-spread}
\end{equation}
Across the final 600 meta-steps, mean spread is 0.866455 for C,
1.253068 for E, and 1.174819 for U.
C$-$U is $-0.308364$ ($[-0.345493,-0.279630]$;
training-diagnostic $p_H=0.000140$), a 26.2\% reduction relative to U.
C$-$E is $-0.386613$ ($[-0.445802,-0.328149]$;
$p_H=0.000140$). The structured Disco103 arm thus gives the four
learners more balanced gradient magnitudes in late training.

\begin{figure}[!htbp]
\centering\includegraphics[width=\textwidth]{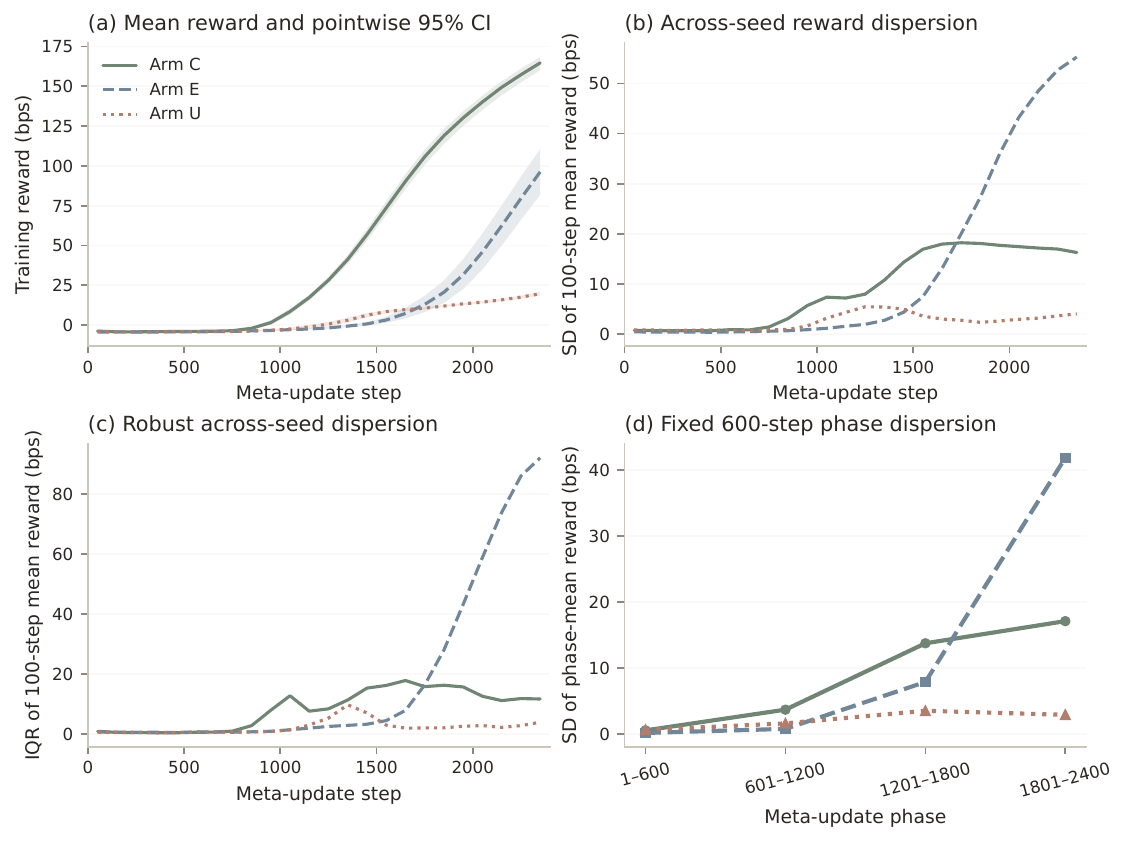}
\caption{Training reward and seed dispersion across all 403,200 logged
meta-steps. Display curves use non-overlapping 100-step averages.
Mean bands are pointwise 95\% seed-bootstrap intervals; standard deviations
and interquartile ranges describe variation across the 56 runs of each arm.
Fixed 600-step phase summaries retain the full unbinned observations.}
\label{fig:dispersion}
\end{figure}

Reward dispersion adds another view of the trajectory.
Across-seed standard deviation of the late-window reward is 17.105 bp in
C, 41.826 in E, and 2.929 in U, at mean levels of 143.451, 56.091,
and 15.501 bp. C combines a substantially higher mean with 59.1\%
lower standard deviation than E. U's small dispersion accompanies its much
lower reward level. Early-window standard deviations are 0.572/0.187/0.643 bp,
so the C/E dispersion comparison changes as learning develops.
Figure~\ref{fig:dispersion} presents all four stages.

\begin{figure}[!htbp]
\centering\includegraphics[width=\textwidth]{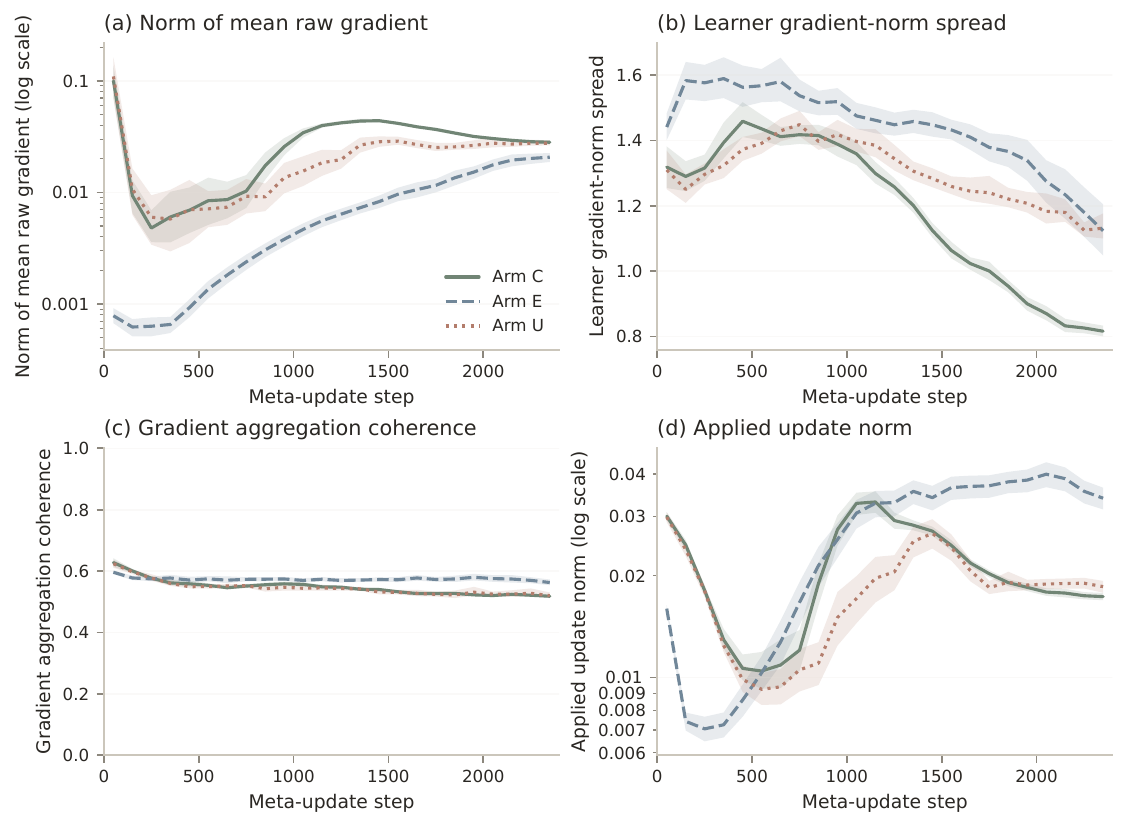}
\caption{Gradient magnitudes and optimizer updates in the shared-Adam
implementation. Spread is defined in Equation~\ref{eq:gradient-spread}.
The four learner meta-gradients are averaged before a single Adam update.
Pre-Adam magnitudes, post-Adam magnitudes, and actual parameter steps describe
different stages of that update; the latter two have the recorded
learning-rate relationship. Statistics are aggregated within seed before
paired inference.}
\label{fig:gradient-dynamics}
\end{figure}

\subsection{Directional and endpoint diagnostics identify distinct effects}

An additional log-derived statistic measures the magnitude retained after
gradient aggregation:
\[
Q_t=\frac{\|\operatorname{mean}_i g_{i,t}\|}
{\operatorname{mean}_i\|g_{i,t}\|}.
\]
Late means are 0.522350 for C, 0.572772 for E, and 0.525293 for U.
The C$-$U difference is $-0.002942$ ($[-0.014948,0.004683]$;
separate two-test $p_H=0.8949$).
This separates the measured improvement in magnitude balance from direction
retention after averaging.

Across the fixed 18 within-arm association tests, E's late gradient spread
correlates negatively with test Sharpe: Spearman $\rho=-0.4341$,
interval $[-0.6232,-0.1969]$, $p_H=0.01962$.
The same correlation is $-0.0578$ in C and $+0.1238$ in U.
C's interval is $[-0.3148,0.2079]$.
These point estimates motivate testing whether initialization changes
the relationship between gradient dispersion and financial performance.
Appendix~\ref{app:gradient} includes the complete association map and
matched-state inner-gradient probes.

The probes further localize gradient behavior. At common trained learner
states, C$-$U all-parameter signal-to-noise ratio is positive, while the
policy-head contrast changes sign when boundary-crossing batches are removed.
Policy-head direction cosine is lower in C in both trained-state variants.
Broader rule changes and better learner-magnitude balance coexist with
state- and block-dependent inner gradient signals. These measurements supply concrete targets for future
interventions on the optimization-to-behavior pathway.

\section{Replication and Statistical Resolution}
\label{sec:resolution}

Few-seed evaluation faces a hard statistical resolution barrier under
two-sided exact sign-flip testing. For a nonzero statistic, the smallest
attainable $p$ value is $2/2^n$: the observed sign assignment and its global
reversal have the same absolute statistic. At $n=3$ the floor is 0.25;
at $n=5$ it is 0.0625. Neither can reach 0.05, even before correction for
multiple tests. Under this testing protocol, three to five paired runs
cannot substantiate a claim of significance at the 5\% level. Effect
estimation and adequate replication must be considered together, as
emphasized in deep-RL evaluation~\citep{agarwal2021precipice,henderson2018matters}.

The 56 matched triplets let us measure how this barrier gives way to useful
resolution for the observed financial effects. We draw 500 subsets at each
size $n=3,5,10,20,30,40$, without replacement within a subset, using
identical seed indices across all arms and endpoints. Every subset retains
the original six metrics and two contrasts in a twelve-test Holm family.
The full $n=56$ case is evaluated once.

\begin{figure}[!htbp]
\centering\includegraphics[width=\textwidth]{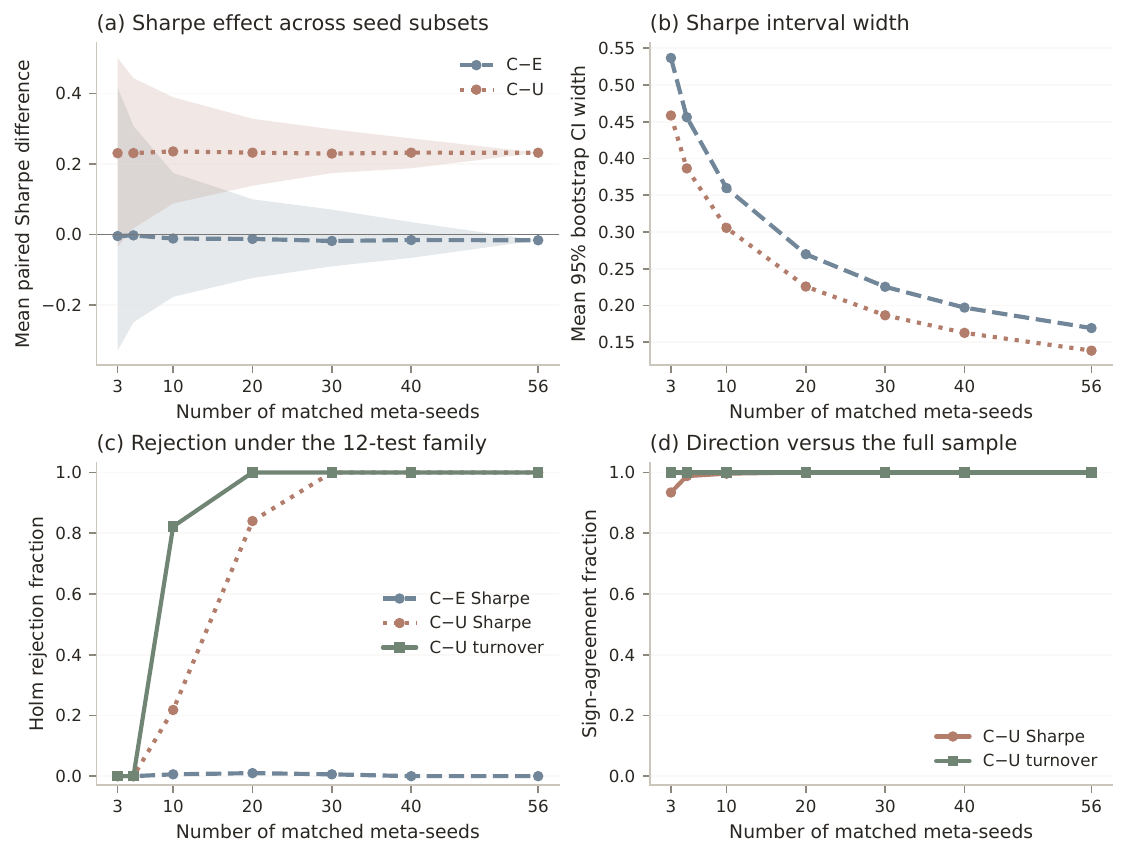}
\caption{Matched-seed sensitivity on the original 56-triplet sample.
Each size below 56 uses 500 subsets with common indices across all twelve
tests. Estimation intervals use 999 paired bootstrap draws per subset;
the complete sample uses 20,000. Sign flips are exact through $n=10$,
Monte Carlo with 9,999 draws at $n=20,30,40$, and 100,000 at $n=56$.
The full-sample rejection indicator is a single 0/1 outcome. Overlapping
subsets describe sensitivity within this archive.}
\label{fig:resolution}
\end{figure}

C$-$U Sharpe has the same positive direction in 98.8\% of five-seed
subsets. Its Holm rejection frequency is 21.8\% at $n=10$, 84.0\%
at $n=20$, and 100\% at $n=30$. The stronger turnover effect reaches
82.2\% at $n=10$ and 100\% at $n=20$. The full-sample C$-$E Sharpe
comparison has $p_H=1$. Figure~\ref{fig:resolution} shows the estimate
distributions, interval widths, and rejection frequencies together.

Replication also improves estimation precision. The mean C$-$U Sharpe bootstrap
interval width falls from 0.3865 at $n=5$ to 0.2258 at $n=20$ and
0.1385 for all 56 pairs.

For these contrasts, 20--30 matched seeds provide an empirical planning
range in which the principal return and turnover effects become reliably
detectable within the observed archive. The result gives a concrete
replication reference for financial RL: report paired effect distributions,
the complete testing family, and sample-size sensitivity together.
Prospective planning can use these observed effects and variances, with
the target task determining the required run count.
Appendix~\ref{app:statistics} specifies each resampling budget.

\section{Discussion}
\label{sec:discussion}

\paragraph{A strong source rule and a useful target experience distribution.}
Disco103's SOTA origin makes the experiment a study of how advanced
self-discovered rules transfer. The two comparisons locate different sources of
value. C$-$E resolves a strong training advantage for the game-derived
initialization, together with changes in drawdown and action concentration.
C$-$U resolves the ten-bar return and turnover gains from organizing
financial experience at that initialization. This decomposition directs
attention to both the rule and its target task population. The shared
structured environment also enables the random-initialized arm to develop
persistent trading, making experience allocation an important part of the
financial inductive bias.

\paragraph{More rule adaptation, less repositioning.}
The financial and geometric results reveal a useful combination. C moves
farther from Disco103 than U and distributes its parameter change across
more singular directions, yet its resulting policies reverse positions
less often. Late learner-gradient magnitudes are also more balanced.
These are complementary signatures of the same controlled change in
experience allocation. The measured action transitions and linear cost
identity explain the execution savings directly; the geometry and gradient
measurements identify candidates for the learning mechanism. Intervening
on gradient balance or update subspaces would test their role in producing
trading persistence.

\paragraph{Experience organization under finite capacity.}
The big world hypothesis places approximate learning under resource
constraints at the center of intelligent behavior~\citep{javed2024bigworld}.
Our task populations make one such allocation choice explicit: each learner
repeatedly encounters a related economic state, and the shared rule combines
what the population learns. This provides an empirical instance of the
experience-centered perspective~\citep{silver2025experience,oaklab2026experience}.
It connects a fixed-capacity system's experience distribution to both its
optimization trajectory and its realized financial behavior. The broader
research opportunity is to discover useful allocations together with
useful update rules.

\subsection{From historical transfer to adaptive execution}
\label{sec:limitations}

\paragraph{Execution models.}
The fixed-policy cost curves establish how the measured behavior responds
to linear trading frictions. Extending the environment with spread,
financing, participation constraints, and nonlinear impact would test
whether that execution advantage survives at realistic trading sizes.
Re-optimizing under each execution model would then distinguish the value
of persistent positions from the value of adapting to the cost schedule.
These experiments build on the complete action trajectories and cost
decomposition provided here.

\paragraph{Market histories and replication.}
Matched seeds resolve algorithmic variation on the shared 36-equity
history. Rolling historical windows and point-in-time universes would
extend this evaluation to changing market samples and constituents.
Such a replication should freeze the horizon and trajectory summaries
before evaluation and enforce splits on payoff endpoints as well as
decision starts. The current lineage contains ten late-2018 eligible
starts whose payoffs reach January 2019, before the test period;
Appendix~\ref{app:boundary} gives the exact dates. These design choices
make the next experiment directly comparable while broadening the
historical evidence.

\paragraph{Learning the experience allocation.}
The present intervention combines economic labels, per-learner date
support, and equal regime weights. A size-matched random partition would
test the value of the labels, and a pooled random-initialized arm would
complete the initialization-by-organization interaction. Continued online
adaptation would then test when task populations should be revised.
Proposition~\ref{prop:truncation} supplies a sensitivity framework for
studying these changing streams; Jacobian probes and a horizon sweep can
connect its constants to the cost of longer derivative windows.
The existing interval and regime-support results provide concrete
conditions against which these extensions can be evaluated.

\section{Conclusion}
\label{sec:conclusion}

The success of Disco103 in games makes financial transfer a substantive test
of self-discovered reinforcement learning. Markets require a learning rule to
extract useful structure from changing experience while accounting for the
economic cost of changing actions. Our results establish experience
organization as a central design choice in that transfer. Under the same
Disco103 initialization and adaptation budget, persistent regime populations
produce a better ten-bar return--turnover profile than pooled experience.
Complete trajectories explain the execution advantage through fewer direct
reversals and longer positions; cost curves translate that behavior into
a wider margin for net returns as trading becomes more expensive.

The optimization result is equally instructive. More persistent trading
accompanies greater rule-parameter movement, broader parameter-change
spectra, and more balanced learner-gradient magnitudes. Economical action
therefore emerges alongside substantial adaptation of the learning rule.
The game-derived prior supplies optimization strength, while target-domain
experience organization shapes how that strength is applied. The derivative
analysis and matched-seed evaluation provide tools for studying both parts
of this process at explicit computational and statistical scales.

For finite agents in a big world, organizing recurring experience is part of
the learning architecture. The next step is to let agents identify useful
task structure and adjust experience allocation as conditions evolve,
testing those choices with continued adaptation and realistic execution.
Combining the optimization ability of self-discovered rules with learned
experience organization offers a concrete route from successful game
algorithms toward more reliable decision-making in markets and other
domains where actions carry costs.

\FloatBarrier
\bibliographystyle{ACM-Reference-Format}
\bibliography{bibliography}
\appendix
\section{Implementation and Reproducibility Details}
\label{app:implementation}

\paragraph{Single-path return precision.}
The ten-bar test window contains 114 non-overlapping decision periods. Its
annualized Sharpe standard-error approximation is 0.469~\citep{lo2002sharpe}.
This market-path approximation is distinct from the paired intervals over
meta-seeds used for the experimental contrasts.

\paragraph{Equity universe.}
The fixed panel contains AAPL, MSFT, NVDA, AMD, INTC, CSCO, ORCL, ADBE, CRM, QCOM,
AMZN, GOOGL, META, NFLX, HD, MCD, NKE, SBUX, JPM, BAC, GS, WFC, AXP, JNJ, UNH,
PFE, MRK, ABT, PG, KO, WMT, XOM, CVX, CAT, BA, and GE.

\paragraph{Cross-sectional features.}
For each date, ranks use only assets whose base features are all finite. The
denominator is that day's valid-asset count. The implementation uses a
double-argsort ordinal mapped linearly to $[-1,1]$; ties receive adjacent
ordinals, and an excluded asset receives 0.0. Missing tradable bars are not
forward-filled; shared SPY/VIX context is forward-filled. Current position is
part of the observation because the transaction cost depends on the previous
position.

\paragraph{Protocol development.}
The training-trajectory summary was selected after inspecting pilot
trajectories, and the five-bar interval had a favorable previously observed
test-probe result. The corresponding results are training-summary and
interval-sensitivity analyses. All reported runs use their final rule
checkpoints. The momentum-book construction uses the training record;
its timing requires a dedicated reconstruction before a fully specified
external replication.

\paragraph{Run completeness and evaluation recovery.}
All 168 main-family runs completed meta-training. Eight main-family and twelve
five-bar evaluation jobs were recovered from their final rule checkpoints after
resource failures. Only evaluation was rerun, with the same scoring procedure.
The arm-independent released-Disco103 reference from a recovered run agrees with
an original run to full floating-point precision on all four evaluation seeds.
The three experimental families contain 168, 48, and 24 runs, respectively,
and are analyzed separately.

\paragraph{Recorded experimental identities.}
The source records call the ten-bar experiment ``wave3'', the five-bar experiment
``fivebar'', and the withheld-regime experiment ``R03''. These identifiers map
to the scientifically named families used in the text. The main comparisons
use the original matched C/E/U results throughout. Additional training or
hardware-specific follow-up experiments are outside these families.

\paragraph{Figure construction.}
Quantitative figures are generated from the recorded seed-level CSV files,
analysis JSON files, and 168 inner-reward training histories. Their means,
intervals, and corrected $p$ values use the corresponding recorded analysis.
The five-bar plot reads the completed six-metric Holm family. Training curves
average non-overlapping groups of 25 meta-steps for display and show the
10th--90th percentile range across seeds. Equation~\ref{eq:trajectory} and the
heatmap use the unbinned data. Heatmap columns retain seed order, and all run-level
plots retain every recorded seed. The conventional RL figure displays four
independent training seeds per algorithm rather than meta-seed pairs.

\subsection{Payoff boundaries in the archived training lineage}
\label{app:boundary}

The temporal split is implemented on decision-start dates. Forward returns
are close-to-next-close differences, and a ten-bar payoff includes the
next close after its final forward-return index. This distinguishes an
eligible decision date from the final date used to realize its payoff.

The original meta-training regime pools retain ten dates at the end of
2018 whose payoffs extend into validation. All ten belong to the
high-volatility reversal pool and also occur in U's union of the pools.
Their starts are December 17--21, 24, 26--28, and 31;
their realized endpoints are January 2--4, 7--11, 14, and 15, 2019.
The census covers 360 valid asset/start pairs. The other three pools
have no such eligible starts. The original implementation files match
the archived training source, and the archived C/m37 pool labels match
the exported labels used for this audit. These are eligibility counts;
historical sampled frequencies and resulting parameter effects are
not identified by that census.

The frozen-rule inner evaluator uses a different random-window environment.
Its latest permitted episode begins on 2018-07-11, takes its final
decision on 2018-12-17, and realizes its last payoff on 2019-01-02.
There are 36 eligible asset/window pairs at this endpoint out of 74,108.
Replaying the saved gradient-probe actions reproduces every recorded
reward, position component, and terminal indicator exactly.
Each learner-state condition contains six endpoint-crossing transitions
among 172,032 stored transitions; the three contexts contain one, three,
and two respectively. Filtering their affected whole batches retains
7/5/7 batches, whose latest payoffs are December 31, December 31,
and December 28, 2018. This yields the strict-input probe comparison in
Appendix~\ref{app:probes}; the rules and trained learner anchors retain
their original training lineage.

The deterministic actor schedule for inner evaluation seeds 0 and 1
contains 111 and 110 boundary-ending actions, respectively. Of these,
104 and 106 enter replay after removal of each rollout's final action.
These counts concern actor data insertion; repeated replay sampling and
nonzero policy positions are separate quantities.
The audited endpoints precede the test decision boundary of 2021-12-31.
A strict training variant would constrain each payoff endpoint as well
as its decision start and retrain the compared rules and learners under
that constraint. The reported analyses preserve the archived lineage.

\subsection{Complementary frozen-rule policy sample}

The selected meta-seeds are
\[
\{0,1,2,4,11,17,22,24,26,29,37,40,43,44,46,47\}.
\]
Selection uses seed 20260927 before the new inner evaluations.
Every C/E/U final rule is frozen; its learner is initialized anew and
trained for 3,000 actor iterations, with 2,993 learner updates after
replay warm-up. Evaluation seeds 0 and 1 define 96 policies.
The new runs use an NVIDIA RTX 5090 and preserve the recorded configuration,
rule hashes, market-cache hashes, and completion checks.
The 114 common test intervals span the 2021-12-31 opening boundary to
2026-07-21 and generate 10,944 policy-period rows and 393,984
asset-position records. All test asset decisions are valid.

This new inner-learning sample supplies complete trajectories for the
selected frozen rules and is analyzed with its own paired summaries and
twelve-test family. Evaluation seeds 0 and 1 reuse the original numerical
identities; the resulting policies differ from the original scalar archive.
For corresponding identities, median absolute differences are 0.1683 in
Sharpe, 1.2228 percentage points in CAGR, and 0.7249 annual turns;
maximum absolute differences are 1.8242, 9.7328 percentage points, and
8.4552 turns. The two policy samples retain separate outcome records.

\section{Finite-Unroll Derivatives and Batch Perturbations}
\label{app:proof}

\subsection{State and derivative conventions}

Let $z_k$ concatenate inner-policy parameters, differentiable Adam state,
target parameters, and the recurrent state used by the learned update rule.
The map $F_\Phi(z_k,\xi_k)$ includes the local loss, learned targets,
adaptive update, and the implementation's stop-gradient operations.
Fix the sampled batches, a common state path, and $\Phi$ during the
compared unroll. At differentiable points, or using the specified local
automatic derivative at a piecewise-smooth boundary, define
\[
A_k=\frac{\partial F_\Phi}{\partial z}(z_k,\xi_k),\qquad
B_k=\frac{\partial F_\Phi}{\partial\Phi}(z_k,\xi_k).
\]
This is the path derivative of the implemented surrogate. The actual outer
optimizer changes $\Phi$ between windows; the comparison extends the
derivative horizon on the stated fixed local path.

\subsection{Proof of Proposition~\ref{prop:truncation}}

The chain rule gives $D_{k+1}=A_kD_k+B_k$.
The truncated computation treats the boundary state $z_{K-h}$ as constant
with respect to $\Phi$, so $\widetilde D_{K-h}=0$. Its final $h$ steps use
the same state, batches, and Jacobians:
$\widetilde D_{k+1}=A_k\widetilde D_k+B_k$.
Writing $E_k=D_k-\widetilde D_k$ yields
\[
E_{k+1}=A_kE_k,\qquad E_{K-h}=D_{K-h}.
\]
Induction over the retained window therefore gives the exact identity
\[
E_K=A_{K-1}A_{K-2}\cdots A_{K-h}D_{K-h}.
\]
For the terminal loss,
\[
g_K=D_K^\top\nabla_zL+\nabla_\Phi L,\qquad
\widetilde g_K=\widetilde D_K^\top\nabla_zL+\nabla_\Phi L.
\]
The direct derivative cancels. Applying compatible vector and operator
norms proves
\[
\|g_K-\widetilde g_K\|
\leq \|\nabla_zL\|
\left(\prod_{j=K-h}^{K-1}\|A_j\|\right)\|D_{K-h}\|
\leq G\left(\prod_{j=K-h}^{K-1}\|A_j\|\right)\|D_{K-h}\|.
\]
Under $\|A_j\|\leq\rho$ and a uniform $\|D_j\|\leq M$, this is
at most $GM\rho^h$. \hfill$\square$

The uniform bound is needed when comparing different values of $h$ because
the boundary index $K-h$ changes. If $\rho<1$, the envelope decreases
geometrically; the realized error can still be non-monotone due to
directional cancellation. For $\rho\geq1$ the same inequality gives no
decaying envelope. For a sum of intermediate losses
$\mathcal L=\sum_{k=b+1}^K L_k(z_k,\Phi)$, truncating at $b$ gives
\[
\|g-\widetilde g\|
\leq\sum_{k=b+1}^K
G_k\left(\prod_{j=b}^{k-1}\|A_j\|\right)\|D_b\|,
\]
where $G_k$ bounds $\|\nabla_zL_k\|$. The terminal case is one term
of this expression.

\subsection{How experience enters the state path}

Suppose both compared trajectories and their batch representations remain
in a common region on which $F_\Phi$ is Lipschitz in the state with constant
$\rho$ and in the specified batch representation with constant $L_\xi$.
For two batch sequences and two states,
\[
\|z_{k+1}-z'_{k+1}\|
\leq \rho\|z_k-z'_k\|+L_\xi\|\xi_k-\xi'_k\|.
\]
Writing $\delta_k=\|z_k-z'_k\|$ and
$\eta_k=\|\xi_k-\xi'_k\|$, induction gives
\[
\delta_K\leq \rho^K\delta_0+
L_\xi\sum_{j=0}^{K-1}\rho^{K-1-j}\eta_j.
\]
With common initialization, $\delta_0=0$. The equation locates how batch
composition propagates through the inner update. A numerical application
requires a batch-feature metric and local constants; discrete regime
labels themselves supply neither.

For elementary SGD, part of the state Jacobian is $I-\alpha\nabla^2\ell$.
Our augmented state includes adaptive moments and learned targets, so its
Jacobian has additional blocks. The $h=4$ implementation retains these
local derivatives and limits the accumulated chain length by detaching
between windows. The rule spectra and gradient diagnostics in the paper
measure separate observable consequences of adaptation. A sweep over
$h$ with Jacobian-vector probes would connect the bound's quantities to
the empirical cost and variance of longer unrolls.

\section{Complete Geometry and Gradient Diagnostics}
\label{app:geometry}

\subsection{Parameter objects and module accounting}

Each of the 168 runs supplies initialization, checkpoints at steps
300, 600, 900, 1200, 1500, 1800, 2100, and 2400, and a final file.
Each rule contains 42 tensors; geometry is computed in float64.
The final file duplicates step 2400 in tensor values. All 112 C/U
initializations agree; E supplies 56 random initializations.
Displacement and cosine similarity always refer to the corresponding
run's own initialization. Checkpoint path length sums distances between
the stored snapshots, including the initialization.

Input embeddings contain 39,272 parameters, the recurrent and state-gating
core 398,560, and output and feedback heads 316,946.
The 480 parameters of the meta-RNN input MLP belong to the core according
to the implementation's parameter-group constant.
The five-matrix spectral average comprises the trajectory LSTM, state gate,
$y$ target head, $z$ target head, and lifetime LSTM.
Effective rank uses singular-value entropy; energy uses squared singular
values. At initialization, C/U normalized weight effective rank is
0.924723 and E's is 0.945310. This initial difference is retained when
interpreting final C/E spectra.

\begin{table}[!htbp]\centering\small
\caption{All twelve geometry contrasts, $n=56$. Spectral endpoints equally average five matrix summaries within seed. Relative movement uses each run's own initialization. Intervals use 20,000 paired bootstrap draws and $p_H$ corrects the twelve-test geometry family.}
\label{tab:geometry-tests}
\begin{tabular}{llrr}\toprule
Endpoint & Contrast & Mean [95\% CI] & $p_H$\\\midrule
Relative $L_2$ (pp) & C$-$E & $-0.1813\ [-0.3523,+0.0230]$ & $0.1194$\\
Relative $L_2$ (pp) & C$-$U & $+0.5044\ [+0.3564,+0.6400]$ & $0.000120$\\
Cosine distance & C$-$E & $-0.000114\ [-0.000181,-0.000040]$ & $0.0160$\\
Cosine distance & C$-$U & $+0.000226\ [+0.000166,+0.000283]$ & $0.000120$\\
Path straightness & C$-$E & $+0.01504\ [+0.00063,+0.02650]$ & $0.0683$\\
Path straightness & C$-$U & $-0.03852\ [-0.04427,-0.03281]$ & $0.000120$\\
Weight effective rank & C$-$E & $-0.020098\ [-0.020179,-0.020019]$ & $0.000120$\\
Weight effective rank & C$-$U & $+0.000021\ [-0.000002,+0.000043]$ & $0.1194$\\
$\Delta W$ effective rank & C$-$E & $-0.01177\ [-0.01929,-0.00237]$ & $0.0263$\\
$\Delta W$ effective rank & C$-$U & $+0.03518\ [+0.03185,+0.03878]$ & $0.000120$\\
Top-ten energy (pp) & C$-$E & $-0.5197\ [-0.9687,-0.1375]$ & $0.0434$\\
Top-ten energy (pp) & C$-$U & $-1.9131\ [-2.1350,-1.6992]$ & $0.000120$\\
\bottomrule\end{tabular}\end{table}

\begin{figure}[!htb]
\centering\includegraphics[width=\textwidth]{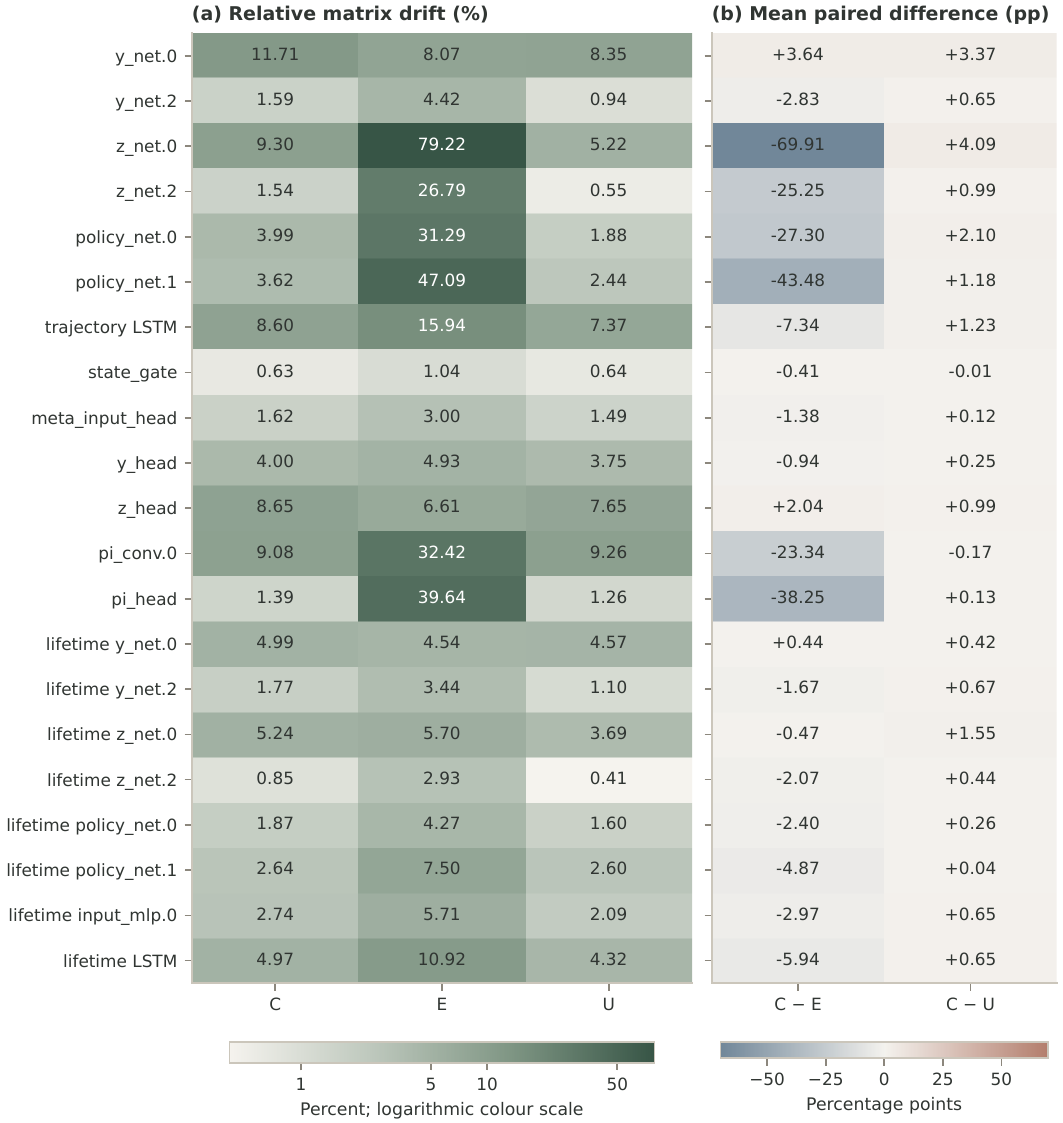}
\caption{Final movement of the 21 native weight matrices and paired
differences. Numbers and colors encode the same normalized displacement.
C moves farther in most matrices, with exceptions including the state gate
and policy-convolution weights. Matrix rows are descriptive decompositions;
the fixed geometry test family applies to the six global summaries.}
\label{fig:matrix-drift}
\end{figure}
\begin{figure}[!htbp]
\centering\includegraphics[width=\textwidth]{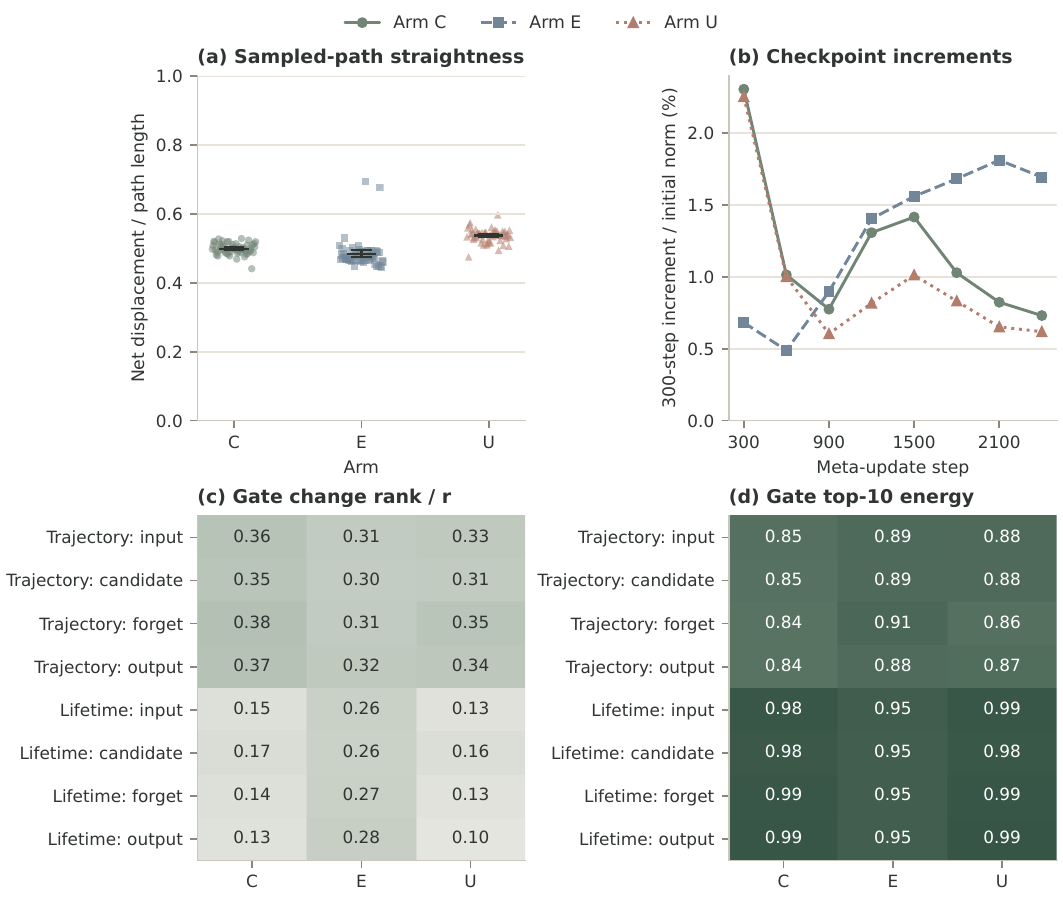}
\caption{Saved-checkpoint paths and recurrent-gate spectra.
Path length joins snapshots spaced 300 updates apart and therefore measures
the stored trajectory. Gate blocks provide a finer decomposition of the
recurrent matrices. Each block remains a parameter-space diagnostic with
its own scale and maximum rank.}
\label{fig:paths-gates}
\end{figure}

\subsection{Shared Adam and log-derived direction retention}
\label{app:gradient}

For learner meta-gradients $g_{i,t}$, the actual aggregation is
$\bar g_t=\frac14\sum_i g_{i,t}$ followed by one shared Adam step.
The market configuration inherits this aggregation from the base
configuration.
The logged pre-Adam norm is $\|\bar g_t\|$.
Using the positive spread $S_t$ and logged extrema, the mean magnitude
can be recovered as
\[
m_t=\frac{\max_i\|g_{i,t}\|-\min_i\|g_{i,t}\|}{S_t}-10^{-12}.
\]
The directional-retention diagnostic is $Q_t=\|\bar g_t\|/m_t$.
All 403,200 reconstructed values satisfy $0\leq Q_t\leq1$, and $m_t$
lies between its recorded extrema. The two late-window contrasts form
a separate exploratory family because this diagnostic was derived after
the module plan was fixed.

\begin{figure}[!htbp]
\centering\includegraphics[width=\textwidth]{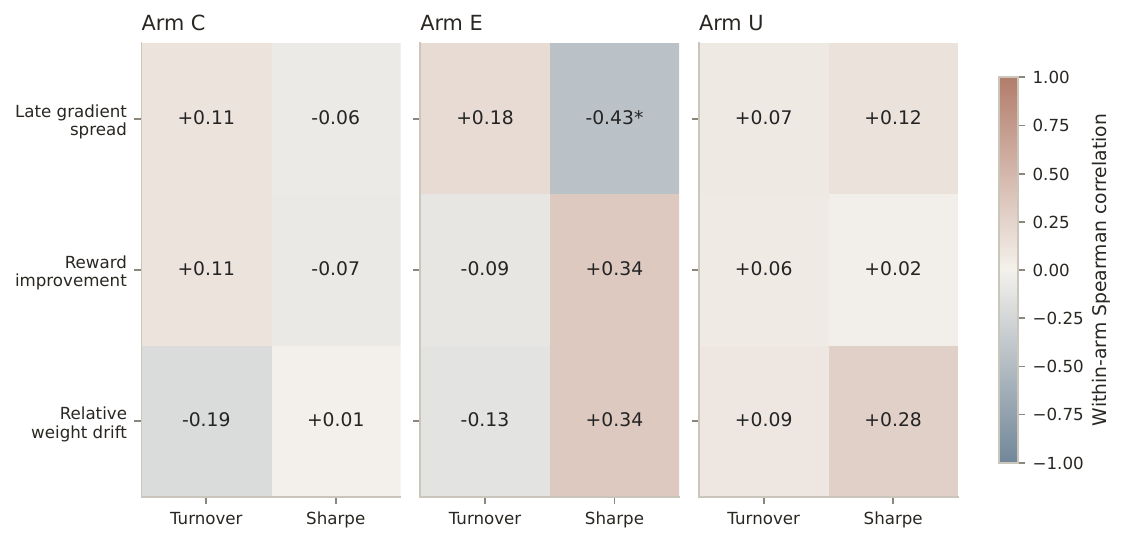}
\caption{Within-arm associations between three training diagnostics and two
test outcomes, all 56 original meta-seeds. Each cell is a Spearman correlation;
the associated 18-test family includes all three arms. The E gradient-spread/
Sharpe association is the sole result passing Holm correction. Each coefficient estimates an association within its named arm.}
\label{fig:associations}
\end{figure}

\subsection{Matched-state gradient probes}
\label{app:probes}

For each rule, compute learner gradients on eight fixed batches at three
common learner/stream contexts. The random-state and trained-state
experiments each use six rule meta-seeds and 432 backward passes.
For gradients $g_b$ across batches, define
\[
\mathrm{SNR}=
\frac{\|\overline g\|}
{\sqrt{B^{-1}\sum_b\|g_b-\overline g\|^2}},
\qquad
\mathrm{cosine}=\frac{1}{\binom B2}\sum_{b<b'}
\frac{g_b^\top g_{b'}}{\|g_b\|\|g_{b'}\|}.
\]
Statistics are calculated for the full learner, backbone, and policy head.
Three contexts are averaged within rule meta-seed before comparison.
The trained contexts use fixed anchors from m37/e0 with recurrent state
reset; a five-rule-seed sensitivity removes the anchor-source meta-seed.
Neither probe takes parameter-update steps.

Random-state full-learner SNR is 10.1090/10.7213/10.1054 for C/E/U.
At trained anchors it is 8.4597/9.5307/8.3857.
The trained policy-head SNR is 10.941/20.277/10.222,
while direction cosine is 0.9736/0.9867/0.9892.
The contrasts depend on both learner state and parameter block.

\begin{figure}[!htbp]
\centering\includegraphics[width=\textwidth]{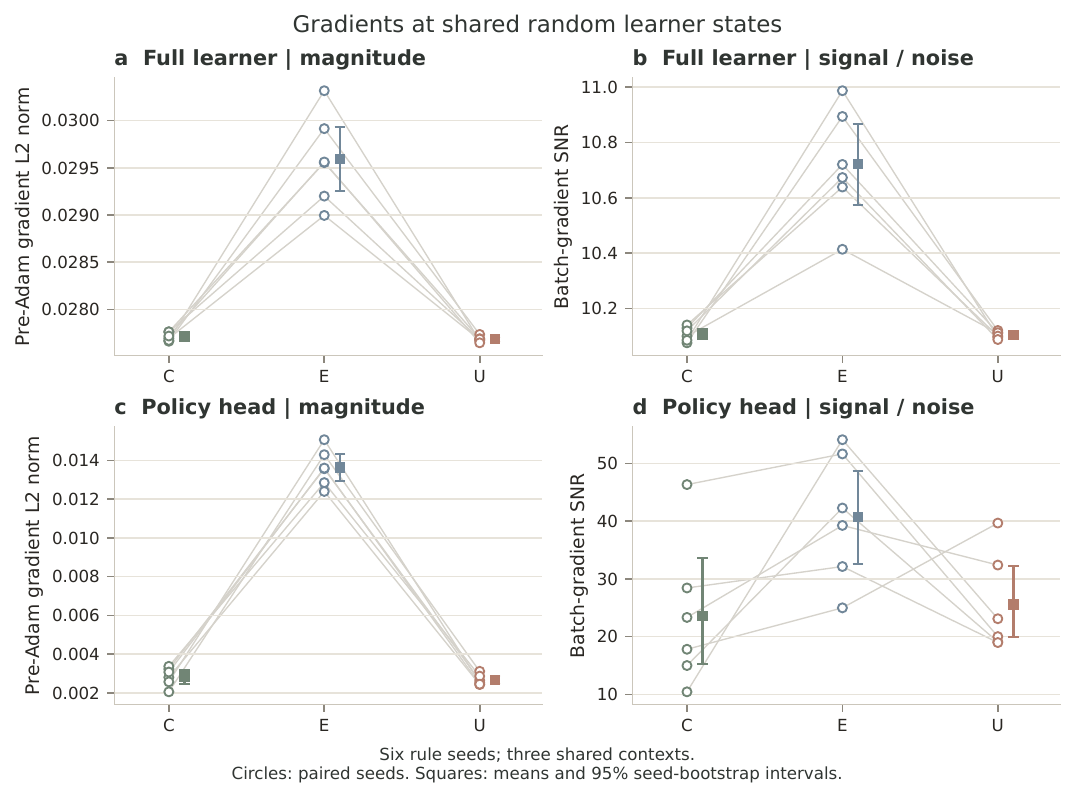}
\caption{Inner-gradient diagnostics on common random learner states and
original fixed batches. Six rule meta-seeds are the paired units after
averaging three contexts per seed. Eight batches generate the gradient
SNR and pairwise direction-cosine summaries. The probe performs no
optimization steps.}
\label{fig:random-probe}
\end{figure}
\begin{figure}[!htbp]
\centering\includegraphics[width=\textwidth]{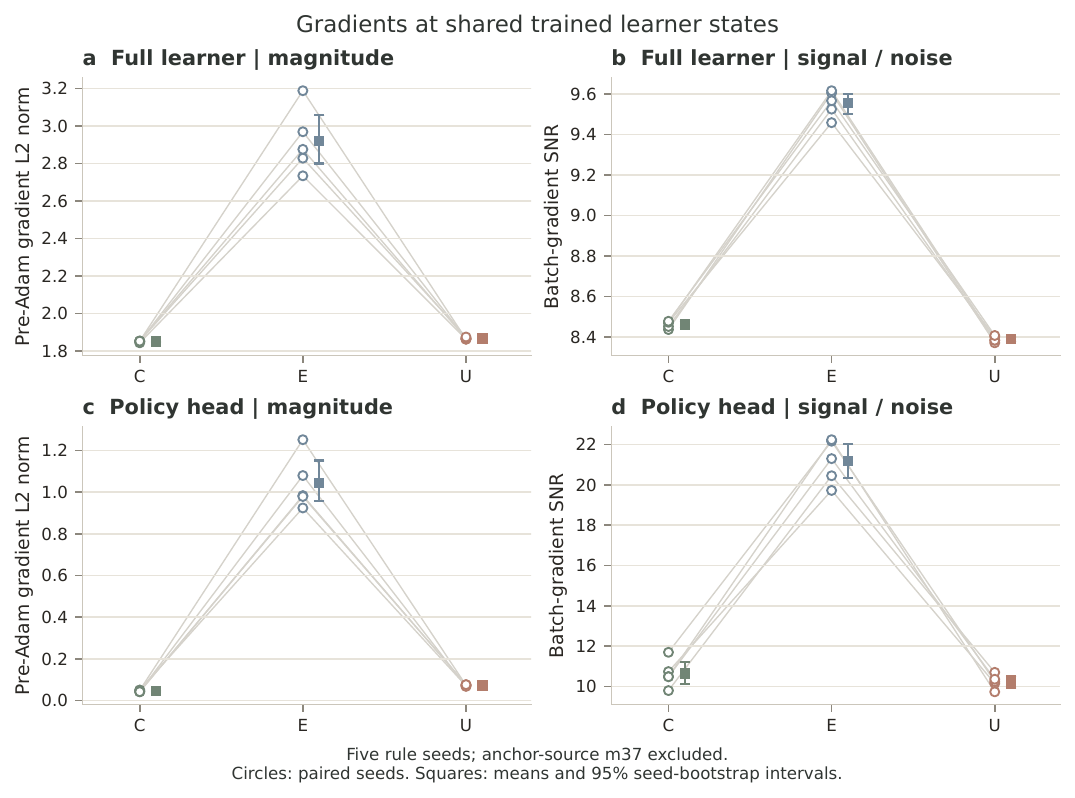}
\caption{Common trained-anchor gradient diagnostics with the anchor-source
rule seed excluded. The three learner anchors remain fixed at m37/e0,
and five other rule meta-seeds form the contrast. These are the original
full batches; strict-batch sensitivity is reported in
Table~\ref{tab:strict-probe}.}
\label{fig:trained-probe}
\end{figure}

\subsection{Strict-batch sensitivity}

Removing whole batches with training payoffs crossing the boundary gives
684 additional backward passes. The three contexts retain seven, five,
and seven batches in both learner-state conditions. The intervention changes
the input batches at the fixed learner states.
Table~\ref{tab:strict-probe} retains the original and strict variants,
including the five-seed exclusion. Full-learner SNR is higher for C at
trained anchors, while strict-batch policy-head SNR is lower.
The state- and block-specific pattern supplies a more precise description
than a single global gradient-quality ranking. Each six-rule variant has
18 exploratory contrasts with a minimum Holm-adjusted $p=0.5625$;
all adjusted values in the five-rule variants are 1. The intervals in
Table~\ref{tab:strict-probe} are pointwise, while these tests control
their stated family. All 108 contrasts across the six variants are retained
in the evidence archive.

\begin{table}[!htbp]
\centering\small
\caption{C$-$U gradient-probe differences and pointwise 95\% paired intervals.
Rows identify learner state, batch set, and rule-seed count.
Rows summarize the matched-state diagnostic experiments.}
\label{tab:strict-probe}
\begin{tabular}{p{3.7cm}rrr}\toprule
Probe variant & Full SNR & Head SNR & Head cosine\\\midrule
Random, original, 6 & $+0.0036$ & $-1.982$ & $-0.00044$\\
95\% interval & $[-.0207,.0262]$ & $[-13.701,11.719]$ & $[-.00266,.00141]$\\
Random, strict, 6 & $+0.0074$ & $+1.141$ & $+0.00020$\\
95\% interval & $[-.0167,.0304]$ & $[-11.376,15.160]$ & $[-.00208,.00213]$\\
Trained, original, 6 & $+0.0740$ & $+0.719$ & $-0.01558$\\
95\% interval & $[.0680,.0810]$ & $[-.0923,1.510]$ & $[-.02410,-.00769]$\\
Trained, original, 5 & $+0.0723$ & $+0.402$ & $-0.01669$\\
95\% interval & $[.0671,.0807]$ & $[-.3079,1.045]$ & $[-.02604,-.00734]$\\
Trained, strict, 6 & $+0.0778$ & $-1.151$ & $-0.01477$\\
95\% interval & $[.0723,.0844]$ & $[-2.039,-.2604]$ & $[-.02267,-.00765]$\\
Trained, strict, 5 & $+0.0763$ & $-1.513$ & $-0.01582$\\
95\% interval & $[.0712,.0836]$ & $[-2.339,-.8556]$ & $[-.02428,-.00733]$\\\bottomrule
\end{tabular}
\end{table}

\section{Financial Definitions and Complete Descriptive Results}
\label{app:accounting}

\subsection{Initial-capital anchoring and ratio definitions}

For net decision returns $R_1,\ldots,R_T$, set
$V_0=1$ and $V_t=\prod_{u=1}^t(1+R_u)$. The anchored signed maximum
drawdown and Calmar are
\[
\mathrm{MDD}_1=\min_{1\leq t\leq T}
\left(\frac{V_t}{\max_{0\leq u\leq t}V_u}-1\right),\qquad
\mathrm{Calmar}_1=\frac{\mathrm{CAGR}}{|\mathrm{MDD}_1|}.
\]
The original stored drawdown begins its running peak at $V_1$.
The initial-capital convention includes the first entry cost in the
drawdown path; both definitions are retained in the evidence tables.
Zero denominators yield missing Calmar values.

\begin{figure}[!htbp]
\centering\includegraphics[width=\textwidth]{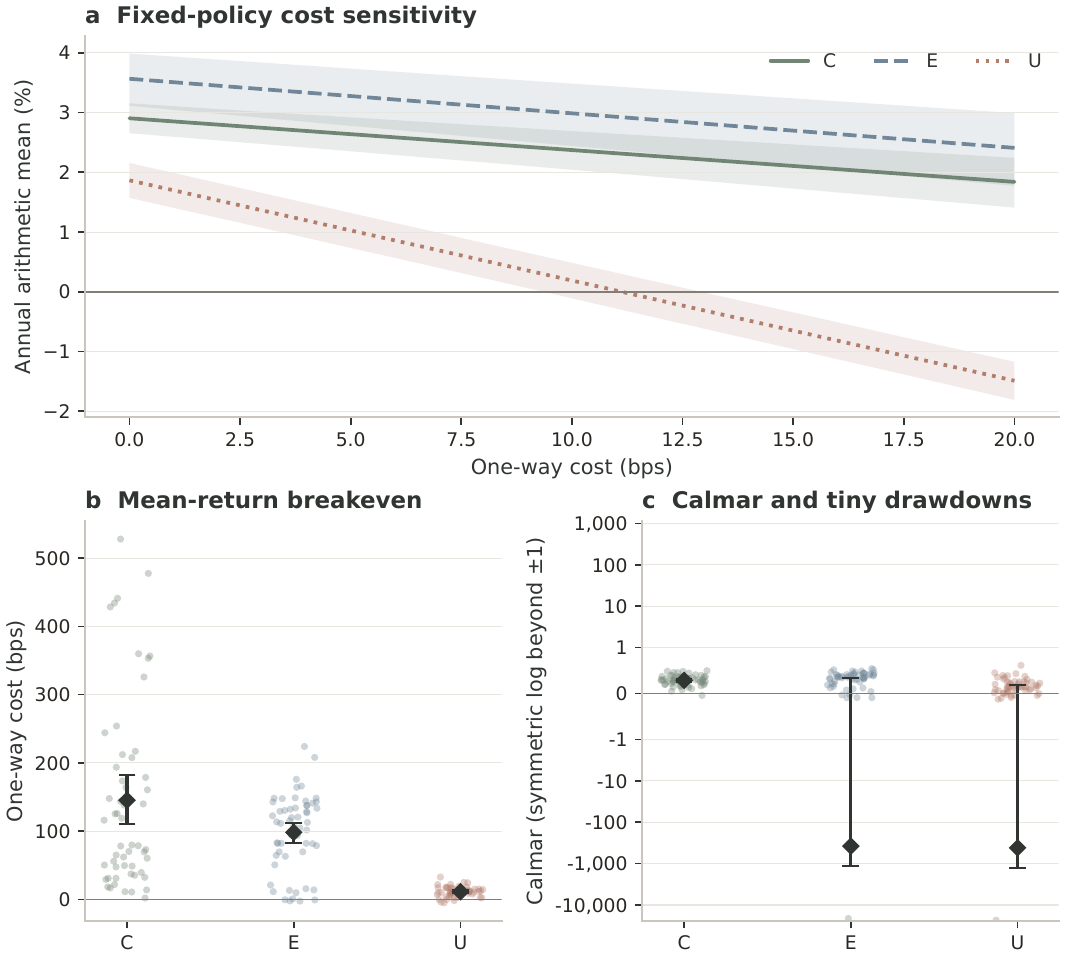}
\caption{Original 56-triplet scalar archive: arithmetic cost sensitivity,
policy-threshold averages, and legacy Calmar. Cost curves are reconstructed
policy by policy from Sharpe, volatility, and turnover. Original Calmar
values use the first post-trade equity as the peak starting point; the
symmetric-log scale retains near-zero-denominator cases. Missing ratios
remain missing. The figure distinguishes cost sensitivity from ratio
conditioning.}
\label{fig:original-cost}
\end{figure}

Across 224 policy evaluations per arm, original Calmar medians are
0.2748/0.3277/0.0888 for C/E/U, with two undefined C values and one
undefined U value. Figure~\ref{fig:original-cost} uses a symmetric-log
scale for the original ratios.\footnote{The first-post-trade convention
gives drawdown approximately $-1.30\times10^{-9}$ and Calmar near
$-84,480$ for E m33/e3; U m33/e0,e1,e3 have drawdown near
$-4.72\times10^{-9}$ and Calmar near $-23,221$. These original values
remain in the archived records.}
The initial-capital definition supplies the drawdown and Calmar comparison
in Section~\ref{sec:risk}.

Arithmetic break-even costs solve Equation~\ref{eq:breakeven}.
Compound break-even costs instead solve
$\prod_t(1+G_t-10^{-4}c\tau_t)=1$ over the specified nonnegative domain.
C/E each have one of 32 policies with negative compound growth at zero
cost, and U has five. The resulting valid meta-seed counts are 15/15/11
because a meta-seed requires both evaluation values to be defined.
Mean nonnegative compound thresholds are 159.70/104.83/16.00 bp on those
sets. Arithmetic thresholds retain all 16 paired meta-seeds and can be
negative. Means of policy thresholds and thresholds of the average
portfolio are different estimands.

\subsection{Downside and empirical tail estimators}
\label{app:risk}

At zero target, the downside moment and annualized Sortino are
\[
d_-=\sqrt{\frac1T\sum_{t=1}^T\min(R_t,0)^2},\qquad
\mathrm{Sortino}=\frac{\sqrt P\,\overline R}{d_-}.
\]
A zero downside denominator gives a missing value. This uses all $T$
periods in the moment, rather than the standard deviation conditional
on negative returns. Sharpe retains the original implementation's
zero-volatility convention of zero.

Order returns increasingly as $R_{(1)},\ldots,R_{(T)}$ and let
$m_\alpha=\lceil(1-\alpha)T\rceil$. Empirical loss VaR is
$-R_{(T-\lceil\alpha T\rceil+1)}$ and ES is
$-m_\alpha^{-1}\sum_{j=1}^{m_\alpha}R_{(j)}$.
For $T=114$, both VaR indices and the ES tail sizes are 6 at 95\%
and 2 at 99\%.
Skewness and Fisher excess kurtosis use the finite-sample-corrected
SciPy estimators with \texttt{bias=False}.
These metric definitions are applied to each policy before equal
evaluation-seed and meta-seed averaging.

\subsection{Transitions and holding-spell aggregation}
\label{app:behavior}

A direct reversal is an adjacent valid pair with
$p_{i,t}p_{i,t^-}=-1$; a stay event has $p_{i,t}=p_{i,t^-}$.
Rates use all adjacent valid asset decisions. Conditional transition rows
use counts of the origin state as their denominator. An unobserved origin
has no defined row. Flat-origin rows are defined for 13/14/19 individual
C/E/U policies and 9/11/14 meta-seeds.

A holding spell is a consecutive nonzero action of the same sign on
one asset. Flat or direct reversal completes it; the end of the test or
an invalid next observation right-censors it. Entry timing unknown after
an invalid observation produces left censoring and exclusion from the
completed-spell mean. All 114 by 36 test decisions are valid in this batch,
so there are no left-censored spells.
C/E/U contain 16,639/14,538/46,030 spells, of which
1,076/1,109/1,152 are right-censored.

The mean completed spell is first computed within policy, then averaged over
the two evaluation seeds and the 16 meta-seeds.
This gives 11.78/7.69/2.85 decisions.
Pooling all completed spells instead gives 5.94/6.16/2.84 because policies
with more short spells contribute more events. The pooled survival
curves use that event-weighted distribution and retain censoring; they
are presented without independent-spell confidence bands.

\subsection{Calendar and opening-state slices}
\label{app:financial-slices}

All arms use the same fixed intervals. State labels use lagged information
at opening and the training-period volatility threshold.
The final complete interval ends on 2026-07-21; the cached dates through
2026-07-30 do not supply an additional ten-bar period.
Table~\ref{tab:slices} reports the full levels in basis points per
decision. Calendar rows are classified by interval-ending year.

\begin{table}[!htbp]
\centering\small
\caption{Complementary mean net return at 5 bp by known opening state and
calendar year. Values are bp per ten-bar decision; rows are descriptive
slices on the common history.}
\label{tab:slices}
\begin{tabular}{lrrr}\toprule
Slice & C & E & U\\\midrule
Low-volatility reversal (13 periods) & 29.36 & 42.56 & 23.65\\
Low-volatility momentum (34) & 1.32 & $-1.29$ & $-4.54$\\
High-volatility reversal (33) & 13.58 & 19.99 & 10.83\\
High-volatility momentum (34) & 9.79 & 15.96 & 2.93\\\midrule
2022 & $-30.09$ & $-40.65$ & $-8.20$\\
2023 & 56.26 & 82.55 & 43.82\\
2024 & $-2.43$ & $-9.48$ & $-11.48$\\
2025 & 16.12 & 19.12 & 13.29\\
2026 (partial) & 15.08 & 30.23 & $-23.25$\\\bottomrule
\end{tabular}
\end{table}

\subsection{Slot coefficients and return-equivalent exposure}
\label{app:exposure}

For all-valid $N=36$ observations, distributing the cross-sectional
mean in the original gross return proves
Equation~\ref{eq:effective-exposure}. Adding the same number to every
$H^{\mathrm{raw}}_i$ changes gross return by that number times
$\sum_iq_i=0$. This exact invariance concerns a common additive
cross-sectional component.
The coefficients reconstruct the relative-return calculation, while
execution costs use changes in $p$. For example, moving all slots from
flat to long has $q=0$ before and after, but incurs an entry cost.

\begin{table}[!htbp]
\centering\small
\caption{Action-slot and return-equivalent coefficient diagnostics.
Every arm has 16 defined meta-seed summaries. HHI conditions on nonzero
absolute coefficient sum within each policy before equal averaging.}
\label{tab:exposure}
\begin{tabular}{lrrr}\toprule
Diagnostic & C & E & U\\\midrule
Slot HHI, nonflat periods & 0.04338 & 0.02959 & 0.02787\\
$q$ HHI, nonzero-$q$ periods & 0.03754 & 0.03764 & 0.03020\\
Mean $\sum_i|q_i|$, all periods & 0.80605 & 0.78539 & 0.93184\\
Zero-$q$ periods (\%) & 0.5757 & 0.1919 & 0.0000\\
Mean $\sum_i|p_i|/36$ & 0.92771 & 0.95875 & 0.99686\\
All-flat periods (\%) & 0.5208 & 0.0000 & 0.0000\\\bottomrule
\end{tabular}
\end{table}

Each arm contributes 3,648 policy-periods.
C, E, and U have 21, 7, and 0 zero-$q$ periods, respectively.
The corresponding valid period counts for conditional $q$-HHI are
3,627, 3,641, and 3,648.
Nineteen C zero-$q$ periods are all-flat and two have constant nonzero
actions. All seven E zero-$q$ periods have constant nonzero actions.
Thus 0.576\% zero-$q$ in C and 0.521\% all-flat decisions are different
quantities.
At the raw-cache level, the maximum reconstruction residual is
$2.78\times10^{-17}$. Against the separately rounded excess-return cache
it is $1.49\times10^{-9}$, consistent with float32 cache differences.

\subsection{Factor attribution and market-time uncertainty}
\label{app:factors}

The six regressors are the official Fama--French market, size, value,
profitability, and investment factors plus momentum~\citep{french2026data}.
Daily decimal returns are summed over the exact ten-bar payoff endpoints,
matching the arithmetic holding-return construction.
For the arm-average return sequence, fit
\[
R^{\mathrm{net}}_t=\alpha+\beta^\top f_t+\epsilon_t .
\]
The dependent return already uses cross-sectional excess accounting, so no
second risk-free-rate subtraction is applied.
The intercept satisfies $\hat\alpha=\overline R-\hat\beta^\top\overline f$;
the full fitted residual has sample mean zero.
Annualization multiplies the intercept by 25.
HAC intervals use Bartlett weights, lag 2, an $n/(n-k)$ finite-sample
correction, and normal critical values. Lags 1 and 4 and individual-policy
fits are preserved in the data.

\begin{table}[!htbp]
\centering\small
\caption{Six-factor regression of the arm-average complementary return
sequence. Intervals are market-time HAC intervals, not seed-bootstrap
intervals. Annual intercepts are percentage points.}
\label{tab:factors}
\begin{tabular}{lrrr}\toprule
Arm & Market loading [95\% CI] & $R^2$ & Annual intercept [95\% CI]\\\midrule
C & $0.1464\ [0.0986,0.1943]$ & 0.4099 & $1.182\ [-2.680,5.045]$\\
E & $0.2074\ [0.1349,0.2798]$ & 0.4747 & $2.257\ [-3.298,7.813]$\\
U & $0.0317\ [-0.0324,0.0959]$ & 0.0838 & $1.843\ [-1.731,5.417]$\\\bottomrule
\end{tabular}
\end{table}

\begin{figure}[!htbp]
\centering\includegraphics[width=\textwidth]{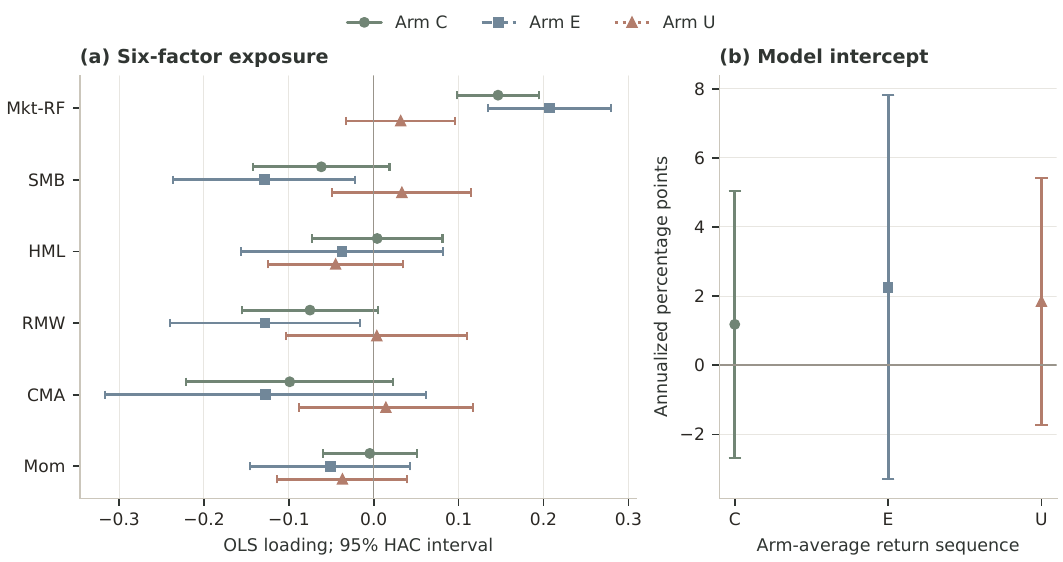}
\caption{Six-factor loadings and model-conditional intercepts of the
arm-average return series. Daily factors are arithmetically aligned to
the 114 ten-bar returns. Error bars are 95\% HAC lag-2 intervals.
The intercept panel uses arithmetic annualization by 25; all three
intercept intervals span zero.}
\label{fig:factors}
\end{figure}

\section{Statistical Families and Reproduction Map}
\label{app:statistics}

\subsection{Replication units and fixed comparison families}

A rule meta-seed is the paired unit in the original and complementary
C/E/U analyses. Original outcomes average four evaluation seeds;
complementary outcomes average two. We preserve the complete intersection
of defined meta-seeds for each endpoint. Assets, periods, checkpoints,
and inner evaluations supply repeated observations inside that unit.

\begin{table}[!htbp]
\centering\small
\caption{Inference families. CI denotes a pointwise paired-seed percentile
bootstrap interval. Each row uses its stated Holm family, except those
marked raw. Probe variants each have their own family. MC sign flips
include the plus-one correction.}
\label{tab:families}
\begin{tabular}{>{\raggedright\arraybackslash}p{4.5cm}r>{\raggedright\arraybackslash}p{3.5cm}>{\raggedright\arraybackslash}p{5.0cm}}\toprule
Family & Tests & Paired units & Inference\\\midrule
Original ten-bar outcomes & 12 & 56 meta-seeds & 100,000 MC flips; 20,000 CI\\
Original five-bar outcomes & 12 & 16 meta-seeds & Exact flips; 20,000 CI\\
Original training progress & 2 & 56 meta-seeds & 100,000 MC flips; 20,000 CI\\
Five-bar training progress & 2 & 16 meta-seeds & Exact flips; 20,000 CI\\
Released-rule comparisons & 3 & 56 meta-seeds & 100,000 MC flips; raw $p$\\
Regime withholding & 4 & 6 meta-seeds per split & 64 exact flips; raw $p$\\
Geometry endpoints & 12 & 56 meta-seeds & 100,000 MC flips; 20,000 CI\\
Training diagnostics & 14 & 56 meta-seeds & 100,000 MC flips; 20,000 CI\\
Log-derived coherence & 2 & 56 meta-seeds & 100,000 MC flips; 20,000 CI\\
Within-arm associations & 18 & 56 seeds per arm & 100,000 permutations; 20,000 CI\\
Complementary finance & 12 & 16 meta-seeds & 65,536 exact flips; 20,000 CI\\
Original scalar extension & 6 & 56 meta-seeds & 100,000 MC flips; 20,000 CI\\
Gradient-probe variants & $6\!\times\!18$ & 6 or 5 rule seeds & 64 or 32 exact flips; 20,000 CI\\\bottomrule
\end{tabular}
\end{table}

The original main-family analysis uses random seed 20260806.
The new geometry and financial analyses use 20260927.
The training-diagnostic intervals and adjusted values belong to their
14-test family; the original training-progress results belong to their
two-test family. Identical point estimates can therefore have slightly
different bootstrap endpoints and adjusted $p$ values in those analyses.
Tables~\ref{tab:financial-contrasts}, \ref{tab:geometry-tests}, and
\ref{tab:training-tests} give the complete respective contrasts.
Descriptive risk, slice, exposure, and matrix-decomposition summaries carry
no additional uncorrected significance claims.
The released-rule comparisons and regime-withholding contrasts retain their
reported raw $p$ values and 20,000-draw paired intervals. The six gradient
variants are detailed in Appendix~\ref{app:probes}. Deterministic-control
intervals resample the shared market path and are separate from these
paired meta-seed families; factor intervals use market-time HAC estimates.

\begin{table}[!htbp]\centering\small
\caption{Complete training-diagnostic family, $n=56$. Late denotes steps 1801--2400; reward improvement subtracts steps 1--600. All fourteen tests share one Holm correction. The archived valid-policy entropy field is a training-task rollout diagnostic, distinct from the calendar validation split.}
\label{tab:training-tests}
\begin{tabular}{llrr}\toprule
Endpoint & Contrast & Mean [95\% CI] & $p_H$\\\midrule
Reward improvement (bp) & C$-$E & $+87.13609\ [+75.67705,+98.18343]$ & $0.000140$\\
Reward improvement (bp) & C$-$U & $+127.87007\ [+122.75988,+131.94705]$ & $0.000140$\\
Pre-Adam norm & C$-$E & $+0.01254\ [+0.01052,+0.01479]$ & $0.000140$\\
Pre-Adam norm & C$-$U & $+0.00335\ [+0.00100,+0.00509]$ & $0.000840$\\
Post-Adam norm & C$-$E & $-193.77998\ [-214.89149,-169.76653]$ & $0.000140$\\
Post-Adam norm & C$-$U & $-8.85008\ [-14.87782,-3.09057]$ & $0.00872$\\
Learner norm spread & C$-$E & $-0.38661\ [-0.44580,-0.32815]$ & $0.000140$\\
Learner norm spread & C$-$U & $-0.30836\ [-0.34549,-0.27963]$ & $0.000140$\\
Update norm & C$-$E & $-0.01938\ [-0.02152,-0.01698]$ & $0.000140$\\
Update norm & C$-$U & $-0.00089\ [-0.00149,-0.00031]$ & $0.00872$\\
Inner total loss & C$-$E & $+1.03988\ [+0.93920,+1.14169]$ & $0.000140$\\
Inner total loss & C$-$U & $+0.30379\ [+0.18316,+0.44966]$ & $0.000140$\\
Training-task policy entropy & C$-$E & $-0.42177\ [-0.45676,-0.38683]$ & $0.000140$\\
Training-task policy entropy & C$-$U & $-0.08565\ [-0.10819,-0.05781]$ & $0.000140$\\
\bottomrule\end{tabular}\end{table}

\subsection{Subset-sensitivity procedure}

Each $n=3,5,10,20,30,40$ uses 500 sampled subsets of the 56 original seeds.
Sampling is without replacement inside each subset; subsets can overlap.
The same indices define every endpoint and both contrasts in that subset.
A two-sided sign-flip mean test is enumerated through $n=10$.
For $n=20,30,40$ it uses 9,999 Monte Carlo assignments and a plus-one
correction. Subset percentile intervals use 999 bootstrap resamples.
The full sample uses its 100,000-flip and 20,000-bootstrap budgets.
Rejection frequencies describe these subsets rather than independent
new experimental trials.

\begin{table}[!htbp]
\centering\small
\caption{Direction and Holm-rejection frequencies in the subset analysis.
The $n=56$ row is the single full sample.}
\label{tab:subset}
\begin{tabular}{rrrrr}\toprule
$n$ & \shortstack{C$-$U Sharpe\\positive (\%)} &
\shortstack{C$-$U Sharpe\\reject (\%)} &
\shortstack{C$-$U turnover\\reject (\%)} &
\shortstack{C$-$E Sharpe\\reject (\%)}\\\midrule
3 & 93.4 & 0.0 & 0.0 & 0.0\\
5 & 98.8 & 0.0 & 0.0 & 0.0\\
10 & 99.6 & 21.8 & 82.2 & 0.6\\
20 & 100.0 & 84.0 & 100.0 & 1.0\\
30 & 100.0 & 100.0 & 100.0 & 0.6\\
40 & 100.0 & 100.0 & 100.0 & 0.0\\
56 & 100.0 & 100.0 & 100.0 & 0.0\\\bottomrule
\end{tabular}
\end{table}

\subsection{Artifacts and reproducible construction}

The evidence archive records hashes of all analyzed source files.
The geometry module saves tensor catalogs, displacement trajectories,
matrix/gate spectra, and paired endpoints.
The dynamics module saves training summaries, all association tests, and
subset indices/results. The financial module saves policy- and meta-seed
metrics, cost grids, conditional transitions, holding spells, factor fits,
slices, and return-equivalent exposure checks.
The complementary evaluation preserves the selected rule identities,
configuration, source hashes, and price-cache hashes.

The manuscript source contains all figure PDFs and its bibliography.
Numerical tables and the evidence overview are generated from the copied
CSV files by the accompanying scripts. The reproduction bundle includes
the figure/table inputs and checksums; the original trained-rule and
learner weights remain in the experiment archive.
All 96 complementary policies completed, with the recorded training
values and final learner tensors finite. A clean source-package build
with shell escape disabled reproduces the delivered text and pages.

\end{document}